\documentclass[aps,prb,twocolumn,superscriptaddress,showpacs,longbibliography]{revtex4-2}
\usepackage{amsmath}
\usepackage{graphicx}
\usepackage{amsfonts}
\usepackage{verbatim}
\usepackage{amssymb}
\usepackage{xcolor}
\usepackage{dsfont}
\usepackage{amsmath} 
\usepackage{hyperref}
\usepackage{physics}
\usepackage{multirow}
\usepackage{makecell}
\usepackage{float}

\hypersetup{colorlinks = true, urlcolor = blue, linkcolor = blue, citecolor = blue}

\begin{document}
\title{Rabi-beat characterization of minimal Kitaev chains and Su-Schrieffer-Heeger chains toward non-Abelian braiding}

\author{Tianyu Huang}
    \affiliation{Interdisciplinary Center for Theoretical Physics and Information Sciences, Fudan University, Shanghai 200433, China}

\author{Jie Liu}
    \affiliation{School of Physics, MOE Key Laboratory for Non-equilibrium Synthesis and Modulation of Condensed Matter, Xi'an Jiaotong University, Xi'an 710049, China}
    \affiliation{Hefei National Laboratory, Hefei 230088, China}

\author{Yijia Wu}
	\thanks{Corresponding author: yijiawu@fudan.edu.cn}
    \affiliation{Interdisciplinary Center for Theoretical Physics and Information Sciences, Fudan University, Shanghai 200433, China}
	\affiliation{State Key Laboratory of Surface Physics, Fudan University, Shanghai 200433, China}
	\affiliation{Hefei National Laboratory, Hefei 230088, China}
	
\date{\today}

\begin{abstract}
Minimal Kitaev chains and Su-Schrieffer-Heeger (SSH) chains offer alternative routes to non-Abelian braiding that trade a degree of topological protection for greater experimental accessibility compared with conventional semiconductor-superconductor heterostructures. These platforms host poorman's Majorana zero modes and Jackiw-Rebbi zero modes, respectively. This trade-off, however, necessitates precise parameter control for high-fidelity braiding: the minimal Kitaev chain must be tuned to its ``sweet spot'', whereas the SSH chain requires the on-site energy difference to vanish. We show that coupling an auxiliary quantum dot (QD) to either platform converts departures from these ideal regimes into a beat pattern arising from two Rabi oscillations with slightly different frequencies within the same total-parity sector. The beat frequency and envelope amplitude provide complementary signatures of parameter deviations. These signatures can be extracted from the QD occupation in the minimal Kitaev chain and the non-local fermion parity between the QD and one Jackiw-Rebbi zero mode in the SSH chain. By leveraging recently demonstrated experimental techniques [\textit{Nature} \textbf{660}, 65 (2026)], our Rabi-beat protocol provides a practical means of diagnosing imperfections and identifying parameter regimes suitable for high-fidelity non-Abelian braiding.
\end{abstract}

\maketitle


\section{Introduction}\label{intro}

Majorana zero modes (MZMs) \cite{KitaevChain_2001} have attracted extensive interest for their potential applications in fault-tolerant topological quantum computation (TQC) \cite{Kitaev2003TQC, RMP_TQC}. Among the proposed platforms, semiconductor (SM)-superconductor (SC) heterostructures have been particularly intensively investigated \cite{SC-nanowire_dassarma, SC-nanowire_vonoppen, DELiu_review}. A quasi-one-dimensional SM nanowire proximitized by an $s$-wave SC was proposed in 2010 as a realization of an effective one-dimensional (1D) $p$-wave topological SC \cite{SC-nanowire_dassarma, SC-nanowire_vonoppen}; in the presence of Rashba spin-orbit coupling and Zeeman splitting, it hosts MZMs as its topological end states \cite{SC-nanowire_dassarma, SC-nanowire_vonoppen}. Experiments subsequently reported MZM-related transport signatures, including zero-bias conductance peaks (ZBCPs) \cite{SC-nanowire_exp, HQXu_2012_NanoLett}. However, disorder, defects, and inhomogeneous potentials remain major obstacles to device fabrication and control \cite{DELiu_review, SM-SC_defects2, SM-SC_defects3, SM-SC_fabricate1, SM-SC_transport1, SM-SC_manipulate1, SM_SC_manipulate2}. Moreover, ZBCPs do not unambiguously establish the presence of MZMs, since similar signatures can arise from topologically trivial states such as zero-energy Andreev bound states (ABSs), which are induced by disorder or smooth potential variations \cite{ZBCPreviewkouwenhoven, JieLiu_ABS, ZBCP_mechanisms, DisorderZBCP, TrivialZBCP1, TrivialZBCP2, TrivialZBCP3_ABS}.

These challenges have motivated the pursuit of alternative platforms that trade topological protection for greater experimental accessibility and better control over the effects of disorder and other imperfections. A prominent example is the minimal Kitaev chain (MKC), originally proposed to simplify device architectures and facilitate the identification of Majorana physics \cite{PMM_2012, PMM_Sau_DasSarma_NC_2012}. The MKC is a two-site realization of the Kitaev chain, consisting of two quantum dots (QDs) coupled through a short superconducting segment \cite{PMMs_PRXquantum}. At its ideal parameter point, the ``sweet spot'', it hosts two spatially separated MZMs, known as ``poorman's MZMs'' (PMMs). Its minimal geometry facilitates precise parameter control and reduces ambiguities associated with topologically trivial states such as ABSs. Significant experimental progress has been made toward realizing PMMs \cite{mkcexp23, Kouwenhoven25parityreadout}, including a recent report of a Majorana qubit in this platform \cite{Majorana_qubit_MKC_Kouwenhoven}.

Although idealized MZMs in the MKC are realized only at the sweet spot, the non-Abelian properties associated with its low-energy manifold do not disappear abruptly as the system parameters are continuously tuned away from this point. In particular, for a single MKC with vanishing on-site energies on the two QDs, a mismatch between the elastic cotunneling (ECT) and crossed Andreev reflection (CAR) amplitudes continuously transforms the low-energy modes from PMMs into unitary-symmetry-protected Majorana pairs \cite{Huang2025}. In this regime, the protecting symmetry forbids local mixing between the constituent MZMs, allowing the resulting Majorana pairs to exhibit symmetry-protected non-Abelian (SPNA) statistics \cite{Huang2025, KTLaw_MKP, XJLiu_MKP, hong2022unitary, Symmetry-protected_non-Abelian_MKP, Hong-Yu_Wang_NSR}. In particular, in the limit of vanishing CAR amplitude, these pairs become equivalent to Jackiw-Rebbi zero modes at zero on-site energy \cite{hong2022unitary}.

Jackiw-Rebbi zero modes, first introduced as soliton solutions of the one-dimensional Dirac equation \cite{JackiwRebbi}, also appear as topological edge states in the Su-Schrieffer-Heeger (SSH) chain \cite{SSH}. They provide an alternative route to SPNA statistics \cite{hong2022unitary} and have been proposed as building blocks for TQC \cite{Wu_NSR, DanileLoss_2013_PRL, DanileLoss_2015_PRB, SSH_gates}. Unlike MZMs, they do not require superconductivity and can be realized in Rashba nanowires \cite{rashbaPRL14}, quantum spin Hall insulators \cite{DanileLoss_2015_PRB}, semiconductor QD arrays \cite{SSHsimulation22}, and ultracold atomic systems \cite{Zak_Phase_SSH_cold_atom}, making them attractive candidates for non-Abelian braiding and TQC.

Despite their simpler architectures, both the MKC and SSH chain platforms require precise parameter control to achieve high-fidelity braiding. In the MKC, for example, finite on-site energies of the QDs cause the MZM wavefunctions to spread over both QDs, compromising their ideal localization \cite{leijnse26, PMMs_PRXquantum}. These deviations from the sweet spot also split the low-energy manifold and induce dynamical-phase errors \cite{PMMs_PRXquantum, leijnse26, sato_braidingdynamics, wuABS}. In the SSH chain, an on-site energy difference between the Jackiw-Rebbi zero modes similarly lifts their degeneracy and induces dynamical-phase errors. Although such dynamical-phase errors can be mitigated by appropriately choosing the braiding timescale \cite{Wu_NSR}, on-site energies and finite-size hybridization can further deform the low-energy eigenstates, mixing the ideal parity eigenstates into superpositions of states with even and odd parity \cite{Wu_NSR}. This additional source of error can reduce the braiding fidelity even when dynamical-phase effects are suppressed \cite{ge2025shotnoisesignaturesidentifying}. Thus, both the MKC and SSH chain offer a compromise between experimental accessibility and parameter robustness: their simpler architectures facilitate experimental implementation, but high-fidelity braiding still requires precise parameter control. Characterizing these deviations is therefore essential for assessing and optimizing both platforms.


Here, we use Rabi dynamics to characterize departures from the ideal parameter regimes of the MKC and SSH chain. Rabi oscillations are widely used in quantum computation and control \cite{saffmanRMP_Rydberg, NMR_Rabiosc, Opticalclock_Rabiosc, SM-Spinqubit_Rabiosc}, and coupling an auxiliary QD detector to a Majorana platform has been proposed as a means of characterizing its MZMs \cite{LiuCXrabi,DasarmaRabi}. Rabi beats, in turn, have been proposed as a probe of the energy splitting between parity-even and parity-odd states formed by overlapping MZMs \cite{liujie_rabibeat}. The underlying physical principle is that the detector-coupled system supports two effective Rabi oscillations; when both channels are simultaneously populated, their slightly different frequencies give rise to a slow envelope modulating the rapid oscillations. We show that departures from the ideal parameter regimes generate such beat signals in both the MKC and the SSH chain. These signals can be read out through the QD occupation in the MKC and the non-local fermion parity between the auxiliary QD and one Jackiw-Rebbi zero mode in the SSH chain. Their beat frequencies and envelope amplitudes provide complementary measures of parameter deviations and their impact on braiding robustness. Taken together, our approach provides an experimentally accessible means of diagnosing imperfections in both platforms and assessing their suitability for high-fidelity non-Abelian braiding.

The remainder of the article is organized as follows. Section \ref{SEC:MKC} introduces the MKC-QD setup and uses its Rabi-beat signal to characterize an ECT-CAR mismatch and nonzero on-site energies in Secs. \ref{SUBSEC:MKC B} and \ref{SUBSEC:MKC C}, respectively. Section \ref{SEC:SSH} develops the corresponding analysis for the SSH-QD system, focusing on finite-size hybridization and nonzero on-site energies in Secs. \ref{subsec:SSHfinite} and \ref{subsec:SSHonsite}. Section \ref{SEC:CONCLUSION} summarizes the results and discusses their connection to recent experimental progress \cite{Majorana_qubit_MKC_Kouwenhoven}.


\section{Rabi beat in minimal Kitaev chain} \label{SEC:MKC}

\subsection{Model and setup} \label{SUBSEC:MKC A}
We first consider an MKC consisting of two QDs with on-site energies $E_1$ and $E_2$, coupled through a short superconducting segment \cite{PMMs_PRXquantum, PMM_2012}. The elastic cotunneling (ECT) and crossed Andreev reflection (CAR) amplitudes between the QDs are denoted by $t$ and $\Delta$, respectively. The Hamiltonian is given by $\hat{H}_{\mathrm{MKC}}=\sum_{i=1,2} E_i d_i^\dagger d_i + (t d_1^\dagger d_2+\Delta d_1^\dagger d_2^\dagger+\mathrm{h.c.})$, where $d_i^{\dagger}$ is the creation operator on the $i$-th QD ($i=1, 2$). 
At the ``sweet spot'', $t=\Delta$ and $E_1=E_2=0$, the Hamiltonian reduces to $\hat{H}_{\mathrm{MKC}} = -i\Delta\cdot i(d_1^\dagger-d_1)(d_2^\dagger+d_2)$ and hosts two isolated PMMs, $\gamma_1=d_1^\dagger+d_1$ and $\gamma_2=i(d_2^\dagger-d_2)$, localized on the two QDs \cite{PMMs_PRXquantum, PMM_2012}.
When the sweet-spot condition is violated, namely, when $t\neq\Delta$ and/or $E_i \neq 0$, the low-energy states in the
MKC are no longer idealized PMMs. In particular, for a single MKC with $E_1=E_2=0$, an ECT-CAR mismatch ($t\neq\Delta$) continuously evolves the PMMs into unitary-symmetry-protected Majorana pairs \cite{Huang2025}. The protecting symmetry forbids local mixing between the constituent MZMs, so these pairs retain symmetry-protected non-Abelian (SPNA) statistics \cite{KTLaw_MKP, XJLiu_MKP, hong2022unitary, Symmetry-protected_non-Abelian_MKP, Hong-Yu_Wang_NSR}. By contrast, finite on-site energies or a Y-junction made of three coupled MKCs \cite{leijnse26} can remove the relevant unitary-symmetry protection. The resulting cross-couplings mix different MZMs and can both deform the low-energy eigenstates and lift their degeneracy \cite{hong2022unitary, Huang2025, leijnse26, pandey2026simulation}, thereby changing the geometric and dynamical phases accumulated during braiding \cite{leijnse26}.

\begin{figure}
  \includegraphics[width=0.98\linewidth]{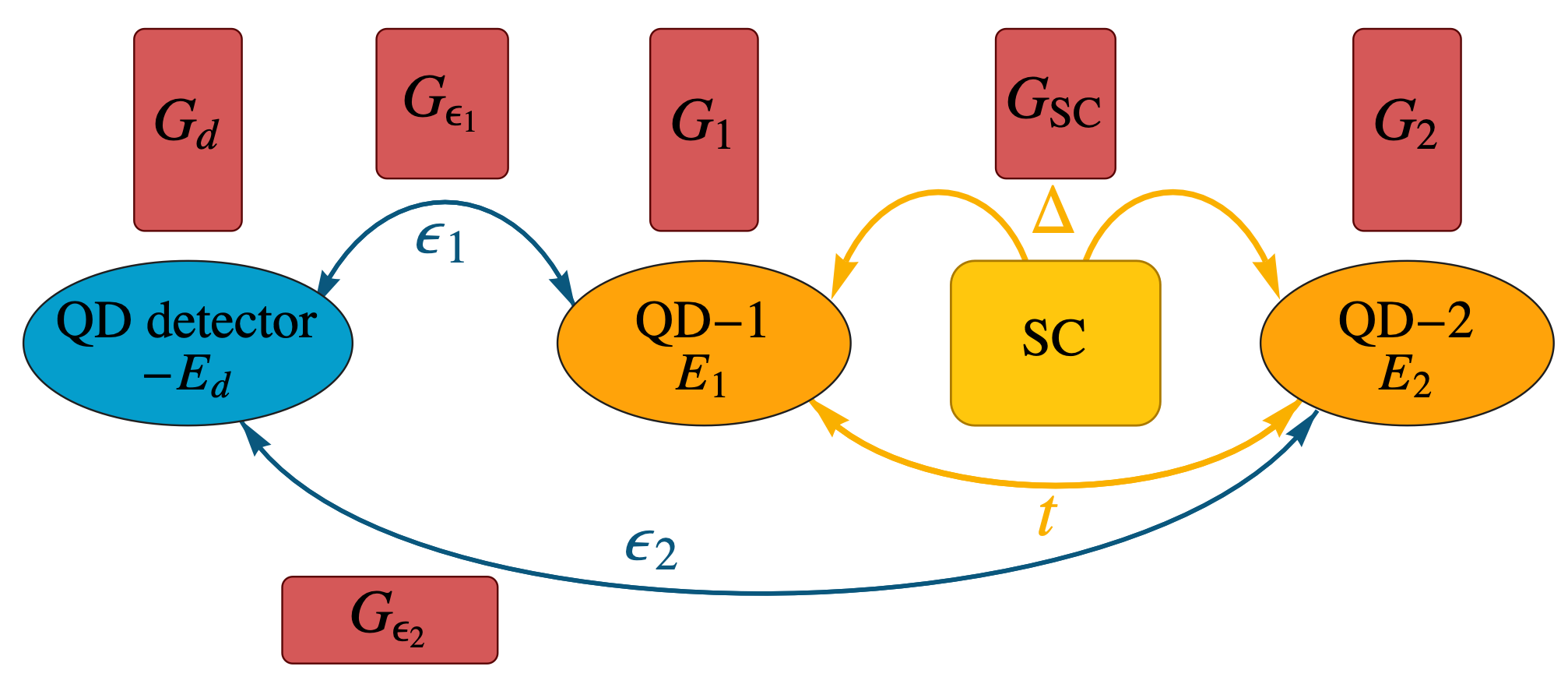}
    \caption{Schematic of the MKC-QD setup. The MKC (orange) consists of two QDs, labeled QD-1 and QD-2, coupled through a short superconducting (SC) segment. The auxiliary QD detector (blue ellipse) is coupled to QD-1 and QD-2 with amplitudes $\epsilon_1$ and $\epsilon_2$, respectively, controlled by gate voltages $G_{\epsilon_1}$ and $G_{\epsilon_2}$ (red rectangles). The on-site energies of QD-1, QD-2, and the auxiliary QD detector are controlled by gate voltages $G_1$, $G_2$, and $G_d$, respectively (red rectangles). The mismatch between ECT and CAR, i.e., $t-\Delta$, can be tuned via the gate voltage $G_{\mathrm{SC}}$, which controls the superconducting segment connecting the two QDs \cite{Kouwenhoven25parityreadout,mkcexp23}.}
    \label{fig:02MKCRABIMODEL}
\end{figure}

We probe deviations from the sweet spot by coupling the MKC to an auxiliary QD detector, as shown in Fig. \ref{fig:02MKCRABIMODEL}. The detector is tunnel-coupled to QD-1 and QD-2 with amplitudes $\epsilon_1$ and $\epsilon_2$, which are independently controlled by $G_{\epsilon_1}$ and $G_{\epsilon_2}$. Placing the detector next to QD-1 gives an exponentially weaker coupling to QD-2, so that $\epsilon_2 \ll \epsilon_1 \ll t$; we also assume a small ECT-CAR mismatch that $|t-\Delta|\ll\epsilon_1\ll t$. The detector on-site energy is $-E_d$, with $E_d\ll\epsilon_1$, while the on-site energies of QD-1 and QD-2 are $E_1$ and $E_2$. These energies are controlled by $G_d$, $G_1$, and $G_2$, respectively. Finally, the gate voltage $G_{\mathrm{SC}}$ tunes the ECT-CAR mismatch by controlling the superconducting segment between the two QDs \cite{Kouwenhoven25parityreadout, mkcexp23}. The resulting MKC-QD system is described by the Hamiltonian:

\begin{align}
            \hat{H}_{\mathrm{MKC-QD}} &= \hat{H}_{\mathrm{MKC}} + \hat{H}_{\mathrm{QD}} + \hat{H}_{\mathrm{T}}, \nonumber\\
        \hat{H}_{\mathrm{MKC}} &= E_1d^{\dagger}_1d_1 + E_2d^{\dagger}_2d_2+\left( t d^\dagger_1d_2+\Delta d^\dagger_1d_2^\dagger + \mathrm{h.c.} \right), \nonumber\\
        \hat{H}_{\mathrm{QD}} &= -E_dd^{\dagger}d, \nonumber\\
        \hat{H}_{\mathrm{T}} &= \epsilon_1  d^\dagger d_1 + \epsilon_2 d^\dagger d_2 + \mathrm{h.c.}.
        \label{model_of_MKC-QD}
\end{align}

\noindent where $d^{\dagger}, d_1^{\dagger}, d_2^{\dagger}$ are the creation operators on the QD detector, QD-1 and QD-2, respectively.


\subsection{Rabi beat characterizing $|t-\Delta|$}\label{SUBSEC:MKC B}

We first consider the case in which the MKC deviates from the sweet spot due to a finite ECT-CAR mismatch, $0<|t-\Delta|\ll t$, while the on-site energies of QD-1 and QD-2 remain zero ($E_1=E_2=0$). The total Hamiltonian $\hat{H}_{\mathrm{MKC-QD}}$ conserves fermion parity and is therefore block diagonal in the fermion-parity sectors. Since the two parity sectors exhibit analogous behavior, we focus on the parity-even sector without loss of generality. Under these conditions, the Hamiltonian takes the form of

\begin{align}
    \hat{H}_{\mathrm{MKC-QD}}^{\mathrm{even}} &= \begin{pmatrix}
        -E_d-t&-\frac{\epsilon_1+\epsilon_2}{2}&0&0\\
        -\frac{\epsilon_1+\epsilon_2}{2}&-\Delta&0&0\\
        0&0&-E_d+t&\frac{\epsilon_1-\epsilon_2}{2}\\
        0&0&\frac{\epsilon_1-\epsilon_2}{2}&\Delta
    \end{pmatrix} + \hat{H}_{\mathrm{I}}
\label{eq:01MKCHAM}
\end{align}

\noindent in the basis of $\{\ket{oo},\ket{ee},\ket{o\tilde{o}},\ket{e\tilde{e}}\}$. The basis states are defined as $\ket{oo} = \frac{1}{\sqrt{2}} (d^\dagger d_2^\dagger - d^\dagger d_1^\dagger ) \ket{0}$, $\ket{o\tilde{o}} = \frac{1}{\sqrt{2}} (d^\dagger d_2^\dagger + d^\dagger d_1^\dagger) \ket{0}$, $\ket{ee} = \frac{1}{\sqrt{2}} (1-d_1^\dagger d_2^\dagger) \ket{0}$, and $\ket{e\tilde{e}} = \frac{1}{\sqrt{2}} (1+ d_1^\dagger d_2^\dagger) \ket{0}$, where $\ket{0}$ denotes the vacuum state. The first label ($o$ or $e$) specifies the fermion parity of the auxiliary QD detector, while the second specifies the parity and energy level of the MKC: $o$ ($e$) denotes the ground state with odd (even) parity, and $\tilde{o}$ ($\tilde{e}$) the corresponding excited state with odd (even) parity. The term $\hat{H}_{\mathrm{I}}$ in Eq. (\ref{eq:01MKCHAM}) provides a perturbative coupling between the two blocks (see Appendix \ref{appendix A}).

After neglecting the higher-order term $\hat{H}_{\mathrm{I}}$ in Eq. (\ref{eq:01MKCHAM}), the MKC-QD system in the parity-even sector decomposes into two independent two-level systems spanned by $\{ \ket{oo}, \ket{ee} \}$ and $\{ \ket{o\tilde{o}}, \ket{e\tilde{e}} \}$, respectively. Each two-level system undergoes Rabi oscillation (see Appendix \ref{appendix A}). For the subspace $\{ \ket{oo}, \ket{ee}\}$, the Rabi frequency is $2\Omega_1$, where $\Omega_1$ is defined as

\begin{equation}
    \Omega_1 = \frac{1}{2}\sqrt{(\epsilon_1+\epsilon_2)^2+(E_d+t-\Delta)^2}, 
    \label{eq:mkcfreq-1}
\end{equation}

\noindent while for the subspace $\{ \ket{o\tilde{o}}, \ket{e\tilde{e}} \}$, the Rabi frequency is $2\Omega_2$, where $\Omega_2$ is defined as

\begin{equation}
        \Omega_2 = \frac{1}{2}\sqrt{(\epsilon_1-\epsilon_2)^2+(E_d-t+\Delta)^2}. 
    \label{eq:mkcfreq-2}
\end{equation}

\noindent Before the initial time $\tau=0$, the detector couplings are switched off ($\epsilon_1=\epsilon_2=0$), and the system is prepared in the Fock state $\ket{\psi(\tau=0)}=d^\dagger d_2^\dagger\ket{0}$, with one electron in the detector and one in QD-2. This preparation can in principle be achieved by loading the two electrons while the dots are decoupled and then switching on the couplings at $\tau=0$. In the parity basis, the initial state is the equal-weight superposition $\ket{\psi(\tau=0)}=\frac{1}{\sqrt{2}}(\ket{oo}+\ket{o\tilde{o}})$. Switching on and holding $\epsilon_1$ and $\epsilon_2$ constant simultaneously excites two Rabi oscillations: one between $\ket{oo}$ and $\ket{ee}$ with frequency $2\Omega_1$ and amplitude $A_1 = \frac{1}{4}\sin^2\theta_1$, and the other between $\ket{o\tilde{o}}$ and $\ket{e\tilde{e}}$ with frequency $2\Omega_2$ and amplitude $A_2 = \frac{1}{4}\sin^2\theta_2$, where $\theta_1 \equiv \arctan\frac{\epsilon_1+\epsilon_2}{E_d+t-\Delta}$ and $\theta_2 \equiv \arctan\frac{\epsilon_2-\epsilon_1}{E_d-t+\Delta}$ (see Appendix \ref{appendix A}).

\begin{figure}[tb]
    \centering
    \includegraphics[width=1\linewidth]{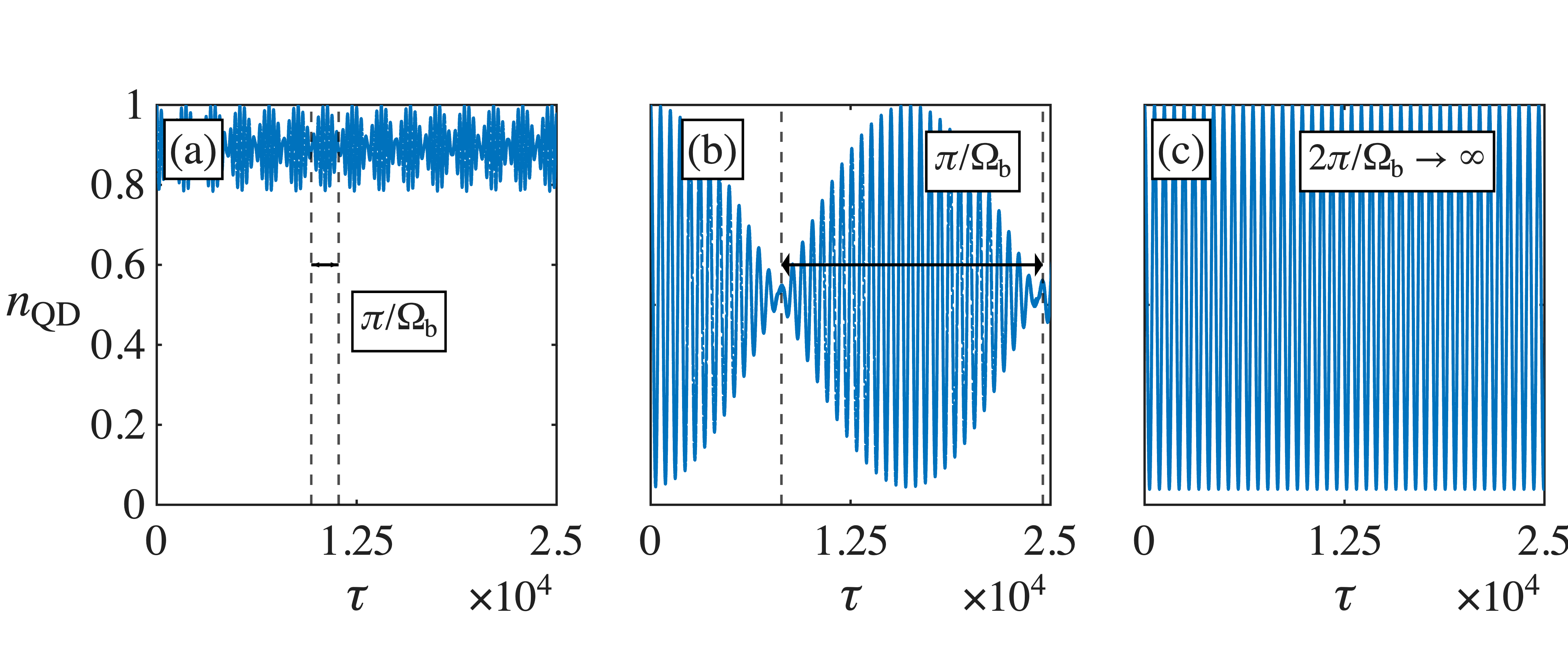}
    \caption{Rabi-beat oscillations of $n_{\mathrm{QD}}$ for three sets of MKC parameters: (a) significantly away from the sweet spot, with $t=0.3$ and $\Delta=0.32$; (b) slightly away from the sweet spot, with $t=0.3$ and $\Delta=0.301$; and (c) at the sweet spot, with $t=\Delta=0.3$. The other parameters are $E_1=E_2=0$, $E_d=0.002$, $\epsilon_1=0.01$, and $\epsilon_2=0$.}
    \label{fig:03MKCbeat}
\end{figure}

For a finite ECT-CAR mismatch, $0<|t-\Delta|\ll t$, with $E_1=E_2=0$ and $E_d, |t-\Delta|, \epsilon_2\ll\epsilon_1\ll t$, the two Rabi oscillations are nearly resonant, $\Omega_1/\Omega_2\approx1$, and have comparable, individually sizable amplitudes, $A_1/A_2\approx1$ and $A_1,A_2\sim1/4$ (see Appendix \ref{appendix Rabiosc}). Their superposition therefore produces a pronounced beat in the detector occupation,
$n_{\mathrm{QD}}=|\langle oo|\psi(\tau)\rangle|^2+|\langle o\tilde{o}|\psi(\tau)\rangle|^2$.
This occupation can be measured by capacitively coupling an additional QD to the detector as a charge sensor \cite{Charge_sensor4, Charge_sensor1, Charge_sensor2, Charge_sensor3, Kouwenhoven25parityreadout}. The resulting time dependence is

\begin{align}
n_{\mathrm{QD}} \approx \frac{1}{2}\sin^2\theta_1 \cos\left[\left(\Omega_1-\Omega_2\right)\tau\right] \cos\left[\left(\Omega_1+\Omega_2\right)\tau\right]
\label{eq:03MKCbeat}
\end{align}

\noindent up to a constant offset (see Appendix \ref{appendix A}). From Eqs. (\ref{eq:mkcfreq-1}), (\ref{eq:mkcfreq-2}), and (\ref{eq:03MKCbeat}), the beat frequency $\Omega_b=|\Omega_1-\Omega_2|$ takes the approximate form $\Omega_b = |\epsilon_2 + \frac{E_d}{\epsilon_1}(t-\Delta)|$ when $E_d, |t-\Delta|, \epsilon_2\ll\epsilon_1\ll t$. Thus, when $\epsilon_2$ is negligible, as expected for a detector placed next to QD-1, $\Omega_b$ directly tracks the ECT-CAR mismatch $|t-\Delta|$.

\begin{figure}[tb]
    \centering
    \includegraphics[width=\columnwidth]{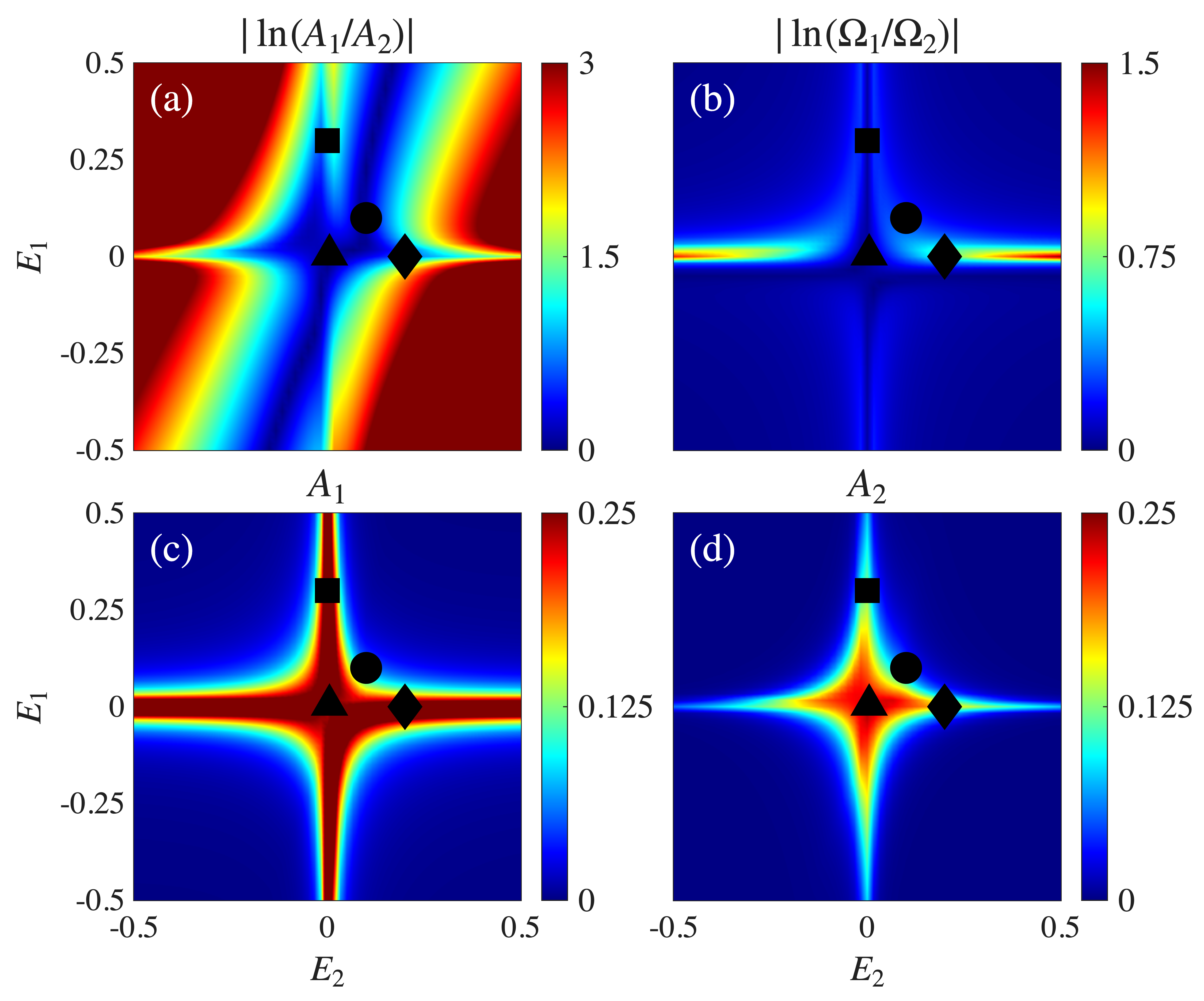}
    \caption{Numerical simulation of the effects of on-site energies $E_1$ and $E_2$ on the Rabi-beat. (a) Logarithm of the amplitude ratio $|\ln(A_1/A_2)|$ as a function of $E_1$ and $E_2$. (b) Logarithm of the frequency ratio $|\ln(\Omega_1/\Omega_2)|$ as a function of $E_1$ and $E_2$. (c) $A_1$ as a function of $E_1$ and $E_2$. (d) $A_2$ as a function of $E_1$ and $E_2$. The labels indicate four representative parameter sets corresponding to the Rabi-beat patterns shown in Fig. \ref{fig:0401MKConsite}. The other parameters are fixed at $t=0.3$, $\Delta=0.301$, $\epsilon_1=0.01$, $\epsilon_2=0$, and $E_d=0.002$.}
    \label{fig:04on-siteMKC}
\end{figure}

Figure \ref{fig:03MKCbeat} illustrates this trend for $\epsilon_2=0$. Far from the sweet spot [Fig. \ref{fig:03MKCbeat}(a)], the beat modulation has a small amplitude and a short period. As the MKC is tuned closer to the sweet spot [Fig. \ref{fig:03MKCbeat}(b)], the beat amplitude increases and its period becomes longer. Finally, when the MKC is tuned exactly to the sweet spot, $t=\Delta$, the two Rabi frequencies coincide, the beat frequency vanishes, and the modulation disappears, leaving an ordinary Rabi oscillation [Fig. \ref{fig:03MKCbeat}(c)]. Monitoring $n_{\mathrm{QD}}$ while tuning $G_{\mathrm{SC}}$ therefore provides a direct way to locate the sweet spot and quantify the mismatch through the beat frequency. Under realistic conditions, decoherence and noise may prevent the full beat pattern from being resolved \cite{Majorana_qubit_MKC_Kouwenhoven}. Nevertheless, the beat frequency and envelope amplitude may remain accessible as complementary indicators of how closely the system approaches the ideal operating regime for high-fidelity braiding.

\begin{figure}[tb]
    \centering
        \includegraphics[width=\linewidth]{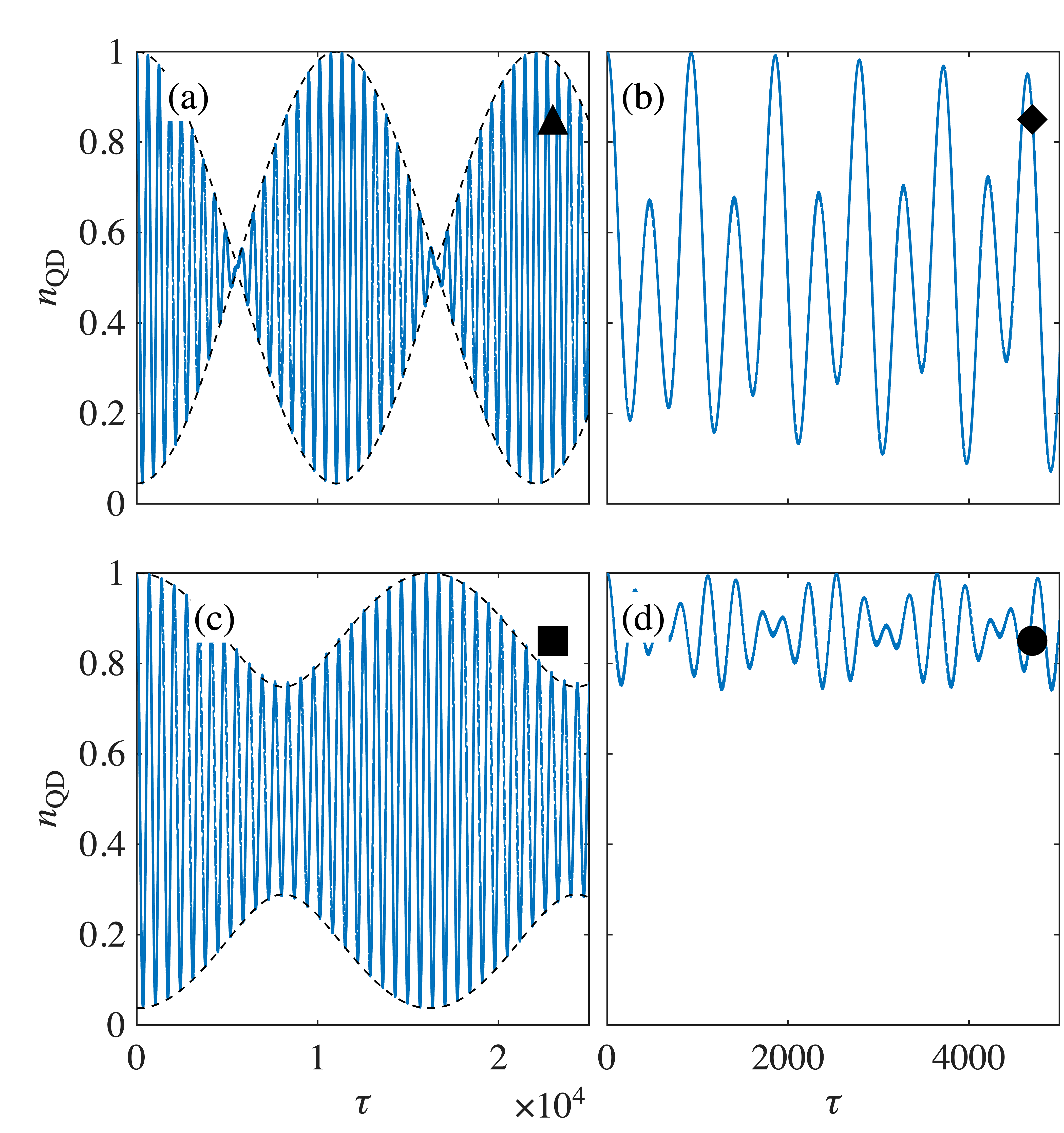}
    \caption{Rabi-beat patterns for four representative sets of on-site energies: (a) $E_1=0.005$, $E_2=0.005$; (b) $E_1=0$, $E_2=0.2$; (c) $E_1=0.3$, $E_2=0$; and (d) $E_1=0.1$, $E_2=0.1$. The black labels in the upper-right corners of the panels identify the corresponding points in the parameter-space plots shown in Fig. \ref{fig:04on-siteMKC}. The other parameters are fixed at $t=0.3$, $\Delta=0.301$, $\epsilon_1=0.01$, $\epsilon_2=0$, and $E_d=0.002$.}
    \label{fig:0401MKConsite} 
\end{figure}


\subsection{Rabi beat characterizing on-site energies $E_i$'s}\label{SUBSEC:MKC C}

Finite on-site energies $E_1$ or $E_2$ also move the MKC away from its sweet spot. They transform the two isolated PMMs, $\gamma_1=d_1^\dagger+d_1$ and $\gamma_2=i(d_2^\dagger-d_2)$, into overlapping MZMs $\gamma$ and $\tilde{\gamma}$ that are no longer localized on individual QDs. Specifically, $\gamma$ becomes a linear combination of $\gamma_1$ and $\tilde{\gamma}_2$, while $\tilde{\gamma}$ combines $\tilde{\gamma}_1$ and $\gamma_2$, with $\tilde{\gamma}_1=i(d_1^\dagger-d_1)$ and $\tilde{\gamma}_2=d_2^\dagger+d_2$ \cite{PMMs_PRXquantum}. In braiding schemes that exchange spatially localized MZMs, including the four-QD Y-junction \cite{Huang2025} and the architecture of three coupled MKCs \cite{leijnse26}, this overlap generates additional cross-couplings and modifies the geometric phase. The associated splitting of the low-energy manifold also produces a relative dynamical phase \cite{leijnse26}.

A pronounced Rabi beat requires the same three conditions identified in Sec. \ref{SUBSEC:MKC B}: nearly equal frequencies $\Omega_1/\Omega_2 \approx 1$, comparable amplitudes $A_1/A_2 \approx 1$, and sizable oscillations in both channels $A_1, A_2 \sim 1/4$. Their violations have distinct signatures: a large frequency mismatch shortens the beat period, unequal amplitudes leave a finite gap between the upper and lower envelopes, and small component amplitudes suppress the entire signal (see Appendix~\ref{appendix Rabiosc}). We retain the initial state $\ket{\psi(\tau=0)}=\frac{1}{\sqrt{2}}(\ket{oo}+\ket{o\tilde{o}})$ and vary $E_1$ and $E_2$. Because analytic expressions for $A_1,A_2$ and $2\Omega_1,2\Omega_2$ are not readily obtained from $\hat{H}_{\mathrm{MKC-QD}}^{\mathrm{even}}$ when either on-site energy is nonzero, we determine them numerically (see Appendix~\ref{appendix:onsite}).

Figure~\ref{fig:04on-siteMKC} maps the amplitude ratio, frequency ratio, and individual oscillation amplitudes over the $(E_1,E_2)$ plane. The only region where all three conditions for a pronounced beat are simultaneously satisfied, namely, $|\ln(\Omega_1/\Omega_2)| \approx 0$, $|\ln(A_1/A_2)| \approx 0$, and $A_1, A_2 \sim 1/4$, is centered around $E_1=E_2=0$, as expected for the sweet spot. The representative point in Fig.~\ref{fig:0401MKConsite}(a), with $E_1=E_2=0.005$ (marked by the black triangle in Fig.~\ref{fig:04on-siteMKC}), lies within this region and exhibits a clear beat pattern with a substantial amplitude and a moderate beat frequency.

The other panels of Fig.~\ref{fig:04on-siteMKC} illustrate how the beat signal diagnoses different types of imperfections. For $E_1=0$ and $E_2=0.2$ (marked by the black diamond in Fig.~\ref{fig:04on-siteMKC}), Fig.~\ref{fig:0401MKConsite}(b) shows that the two component amplitudes remain comparable and sizable, whereas their frequencies differ substantially, resulting in a short beat period. For $E_1=0.3$ and $E_2=0$ (marked by the black square in Fig.~\ref{fig:04on-siteMKC}), Fig.~\ref{fig:0401MKConsite}(c) shows that the frequencies remain close and both component amplitudes remain large, but the significant difference between the component amplitudes leaves a nonzero minimum in the beat envelope. Finally, for $E_1=E_2=0.1$ (marked by the black circle in Fig.~\ref{fig:04on-siteMKC}), Fig.~\ref{fig:0401MKConsite}(d) shows that both component amplitudes are strongly suppressed, resulting in a weak beat signal even though the frequency-matching and relative-amplitude conditions are approximately satisfied. These contrasting patterns demonstrate how the beat frequency and envelope shape jointly reveal different types of deviations from the sweet spot and guide the tuning of $E_1$ and $E_2$ toward zero. A pronounced Rabi-beat pattern emerges only when the on-site energies are tuned sufficiently close to the sweet-spot condition, $E_1=E_2=0$, thereby providing a means to identify the parameter regime suitable for high-fidelity braiding of PMMs.


\section{Rabi beat in Su-Schrieffer-Heeger chain} \label{SEC:SSH}

\subsection{Model and setup}

We now consider the SSH chain, a dimerized one-dimensional system that can be implemented in several non-superconducting platforms \cite{DanileLoss_2015_PRB, rashbaPRL14, SSHsimulation22, Zak_Phase_SSH_cold_atom}. Its topological edge states are Jackiw-Rebbi zero modes \cite{SSH}, which have been proposed as a platform for non-Abelian braiding \cite{Wu_NSR, DanileLoss_2013_PRL, DanileLoss_2015_PRB, SSH_gates}. The low-energy effective Hamiltonian of an SSH chain hosting a pair of Jackiw-Rebbi zero modes reads $\hat{H}_{\mathrm{SSH}} = E_1\psi_1^\dagger\psi_1 + E_2\psi_2^\dagger\psi_2 + ( \epsilon\psi_1^\dagger\psi_2+\mathrm{h.c.} )$, where $\psi_i^\dagger$ and $E_i$ are the creation operator and on-site energy of the $i$-th Jackiw-Rebbi zero mode ($i=1,2$), respectively, and $\epsilon$ denotes the finite-size hybridization between the two modes. At $E_1=E_2=0$, the two Jackiw-Rebbi zero modes can be decomposed into two pairs of MZMs, with the unitary symmetry prohibiting cross-coupling between MZMs belonging to different pairs. This symmetry protection enables the Jackiw-Rebbi zero modes to exhibit SPNA statistics and, in principle, achieve unit braiding fidelity \cite{ge2025shotnoisesignaturesidentifying, hong2022unitary}. In contrast, nonzero on-site energies break the protecting unitary symmetry and compromise the braiding fidelity. The physical mechanisms by which nonzero on-site energies affect the low-energy spectrum and braiding fidelity are discussed in Sec.~\ref{subsec:SSHonsite}.

\begin{figure}
    \centering
    \includegraphics[width=0.98\linewidth]{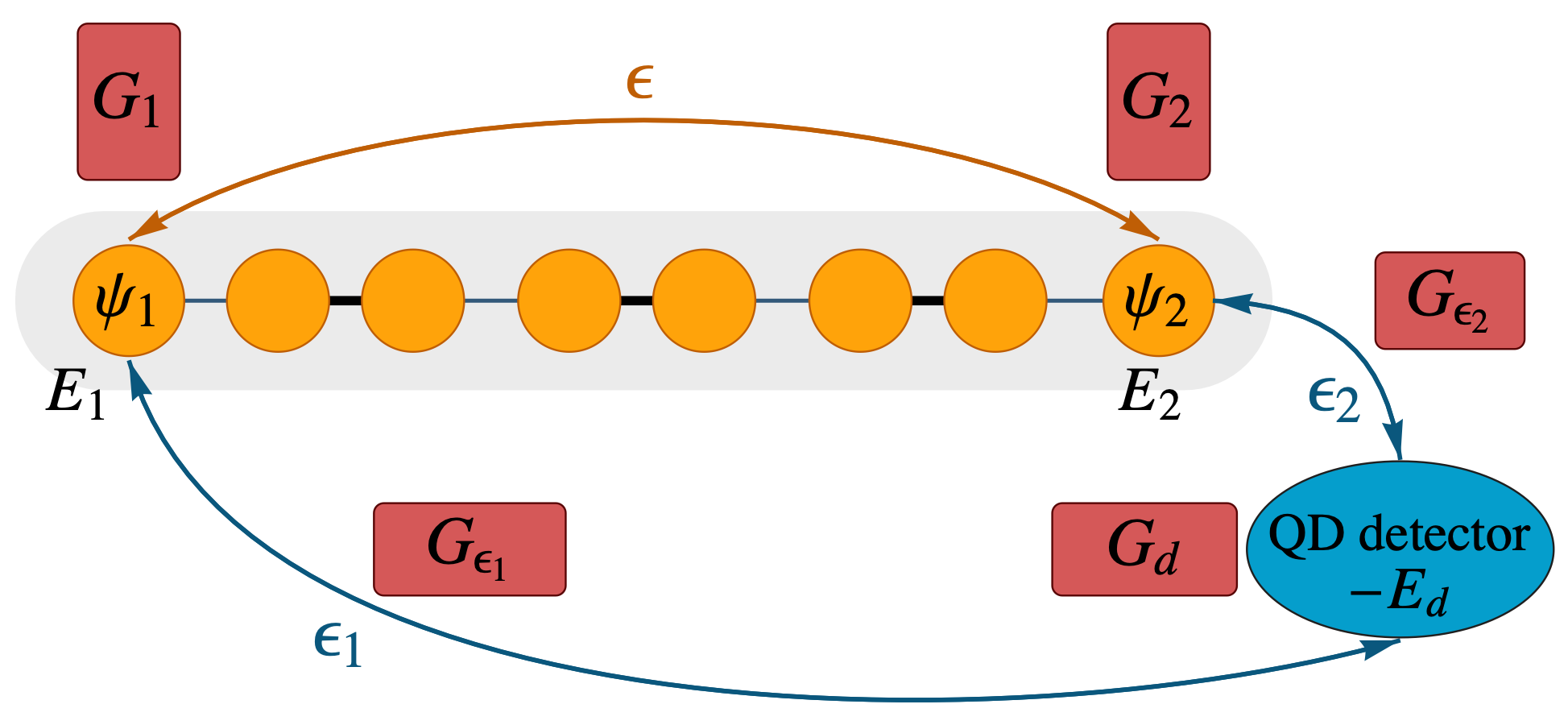}
    \caption{Schematic of the SSH-QD setup. The SSH chain is shown in orange, with its two Jackiw-Rebbi zero modes $\psi_1$ and $\psi_2$ having on-site energies $E_1$ and $E_2$, respectively. The auxiliary QD detector is shown in blue and is coupled to $\psi_1$ and $\psi_2$ with coupling strengths $\epsilon_1$ and $\epsilon_2$, respectively. The corresponding gate voltages $G_{\epsilon_1}$ and $G_{\epsilon_2}$ modulating the coupling amplitudes $\epsilon_1$ and $\epsilon_2$, respectively, are indicated by red rectangles. The gate voltages $G_1$, $G_2$ and $G_d$ controlling the on-site energies of $\psi_1$, $\psi_2$ and the QD detector, respectively, are also indicated by red rectangles.}
    \label{fig:05SSHRABIMODEL}
\end{figure}

We couple the SSH chain to an auxiliary QD detector to probe both the finite-size hybridization $\epsilon$ and deviations of $E_1$ and $E_2$ from zero. As shown in Fig. \ref{fig:05SSHRABIMODEL}, the detector couples to the two Jackiw-Rebbi modes $\psi_1$ and $\psi_2$ with amplitudes $\epsilon_1$ and $\epsilon_2$, controlled independently by $G_{\epsilon_1}$ and $G_{\epsilon_2}$. We place the detector next to the $\psi_2$ end, so that $\epsilon$ and $\epsilon_1$ are comparable and both are much smaller than $\epsilon_2$, i.e., $\epsilon,\epsilon_1\ll\epsilon_2$. The mode on-site energies $E_1$ and $E_2$ are controlled by $G_1$ and $G_2$, while the detector on-site energy $-E_d$ is controlled by $G_d$ and chosen such that $E_d\ll\epsilon_2$. The resulting SSH-QD system is described by the Hamiltonian

\begin{align}
        \hat{H}_{\mathrm{SSH-QD}} &= \hat{H}_{\mathrm{SSH}}+\hat{H}_{\mathrm{QD}}+\hat{H}_{\mathrm{T}}\nonumber,\\
         \hat{H}_{\mathrm{SSH}} &= E_1\psi_1^\dagger\psi_1+E_2\psi_2^\dagger\psi_2 + \left( \epsilon\psi_1^\dagger\psi_2 + \mathrm{h.c.} \right)\nonumber,\\
        \hat{H}_{\mathrm{QD}} &= -E_dd^{\dagger}d\nonumber,\\       
        \hat{H}_{\mathrm{T}} &= \epsilon_1 d^\dagger \psi_1 + \epsilon_2 d^\dagger \psi_2 + \mathrm{h.c.}.
        \label{eq04SSHHAM}
\end{align}

\noindent where $d^{\dagger}, \psi_1^{\dagger}, \psi_2^{\dagger}$ are the creation operators on the QD detector, the first and second Jackiw-Rebbi zero modes, respectively.


\subsection{Rabi beat characterizing finite-size induced hybridization $\epsilon$}\label{subsec:SSHfinite}

As discussed in the Introdunction section, the braiding timescale $T$ must satisfy $T\ll 1/\epsilon$ to suppress braiding errors induced by dynamical phases. We therefore first investigate how the Rabi-beat pattern can be used to characterize the finite-size hybridization $\epsilon$ and thereby determine the appropriate braiding timescale. In this section, we consider the SSH-QD system with a finite hybridization $\epsilon$ and vanishing on-site energies, $E_1=E_2=0$, while retaining the previously introduced condition $\epsilon,\epsilon_1, E_d \ll \epsilon_2$.

The total Hamiltonian conserves fermion parity. As in the MKC-QD system, we focus without loss of generality on the parity-even sector of the SSH-QD system. Under the parameter conditions considered here, the Hamiltonian in this sector, $\hat{H}_{\mathrm{SSH-QD}}^{\mathrm{even}}$, can be decomposed as $\hat{H}_{\mathrm{SSH-QD}}^{\mathrm{even}}=\hat{H}_0'+\hat{H}_{\mathrm{I}}'$, where $\hat{H}_0'$ is block diagonal and takes the form
 
\begin{align}
        \hat{H}_0'&=\frac{1}{2}\begin{pmatrix}
        -\epsilon_2&\epsilon_2&0&0\\
        \epsilon_2&-\epsilon_2&0&0\\
        0&0&\epsilon_2&-\epsilon_2\\
        0&0&-\epsilon_2&\epsilon_2
    \end{pmatrix}\label{eq05SSHHAMEFF01}
\end{align}

\noindent in the basis $\{\ket{f_1},\ket{f_2},\ket{f_3},\ket{f_4}\}$. The basis states are equal-weight combinations of the parity basis states, $\ket{f_{1}}=\frac{1}{\sqrt{2}}(\ket{oo}+\ket{ee})$, $\ket{f_{2}}=\frac{1}{\sqrt{2}}(\ket{o\tilde{o}}+\ket{e\tilde{e}})$, $\ket{f_{3}}=\frac{1}{\sqrt{2}}(\ket{oo}-\ket{ee})$, and $\ket{f_{4}}=\frac{1}{\sqrt{2}}(\ket{o\tilde{o}}-\ket{e\tilde{e}})$. Here, the parity basis states are $\ket{oo} = \frac{1}{\sqrt{2}} (d^\dagger \psi_2^\dagger - d^\dagger \psi_1^\dagger ) \ket{0}$, $\ket{o\tilde{o}} = \frac{1}{\sqrt{2}} (d^\dagger \psi_2^\dagger + d^\dagger \psi_1^\dagger) \ket{0}$, $\ket{ee} = \frac{1}{\sqrt{2}} (1-\psi_1^\dagger \psi_2^\dagger) \ket{0}$, and $\ket{e\tilde{e}} = \frac{1}{\sqrt{2}} (1+ \psi_1^\dagger \psi_2^\dagger) \ket{0}$, where $\ket{0}$ denotes the vacuum state. Following the same labeling convention as in Sec.~\ref{SUBSEC:MKC B}, the first label specifies the fermion parity of the auxiliary QD detector, while the second specifies both the fermion parity and the energy level of the SSH chain. The perturbation term $\hat{H}_{\mathrm{I}}'$ is given by (see Appendix~\ref{appendix B})

\begin{align}
    \hat{H}_{\mathrm{I}}'&=\frac{1}{2}\begin{pmatrix}
        -(\epsilon+\epsilon_1)&0&-E_d-\epsilon&-\epsilon_1\\
        0&\epsilon+\epsilon_1&\epsilon_1&-E_d+\epsilon\\
        -E_d-\epsilon&\epsilon_1&-(\epsilon-\epsilon_1)&0\\
        -\epsilon_1&-E_d+\epsilon&0&\epsilon-\epsilon_1
    \end{pmatrix}.
    \label{eq05SSHHAMEFF02}
\end{align}

\noindent in the same basis $\{\ket{f_1},\ket{f_2},\ket{f_3},\ket{f_4}\}$. 
Since $\hat{H}_0'$ has a twofold zero-energy degeneracy, the effects of $\hat{H}_{\mathrm{I}}'$ must be analyzed using degenerate perturbation theory (see Appendices~\ref{appendix B} and \ref{appendix C}). Retaining terms up to second order in the perturbation, we find that the dynamics in the parity-even sector can be described in terms of two approximately independent two-level subsystems, $\{\ket{f_1},\ket{f_2}\}$ and $\{\ket{f_3},\ket{f_4}\}$, with Rabi frequencies $2\Omega_1$ and $2\Omega_2$, respectively, where

\begin{align}
    \Omega_1&=\frac{1}{2}\left[\epsilon_2+\frac{(\epsilon+\epsilon_1)^2}{2\epsilon_2}+\frac{2\epsilon\epsilon_1}{\epsilon_2}-\frac{E_d}{2}+\frac{E_d^2}{8\epsilon_2}\right],
    \label{eq06SSHFREQ01}
\end{align}

\noindent and

\begin{align}
    \Omega_2&=\frac{1}{2}\left[\epsilon_2+\frac{(\epsilon-\epsilon_1)^2}{2\epsilon_2}-\frac{2\epsilon\epsilon_1}{\epsilon_2}+\frac{E_d}{2}+\frac{E_d^2}{8\epsilon_2}\right].
    \label{eq06SSHFREQ}
\end{align}

Prior to the initial time $\tau=0$, the detector couplings are switched off, and the system is prepared in the state $\ket{\psi(\tau=0)}=\ket{oo}$, with one electron occupying the detector and the SSH chain in its parity-odd ground state. In principle, this state can be prepared by loading the detector and preparing the SSH chain in its parity-odd ground state, followed by adiabatic adjustment of the on-site energies. In the basis defined above, the initial state is an equal-weight superposition, $\ket{\psi(\tau=0)}=\frac{1}{\sqrt{2}}(\ket{f_1}+\ket{f_3})$. Switching on $\epsilon_1$ and $\epsilon_2$ at $\tau=0$ thus simultaneously activates two Rabi oscillation channels: the $\{\ket{f_1},\ket{f_2}\}$ subsystem undergoes Rabi oscillations at frequency $2\Omega_1$ with amplitude $A_1$, while the $\{\ket{f_3},\ket{f_4}\}$ subsystem undergoes Rabi oscillations at frequency $2\Omega_2$ with amplitude $A_2$.

\begin{figure}
    \centering
    \includegraphics[width=1\linewidth]{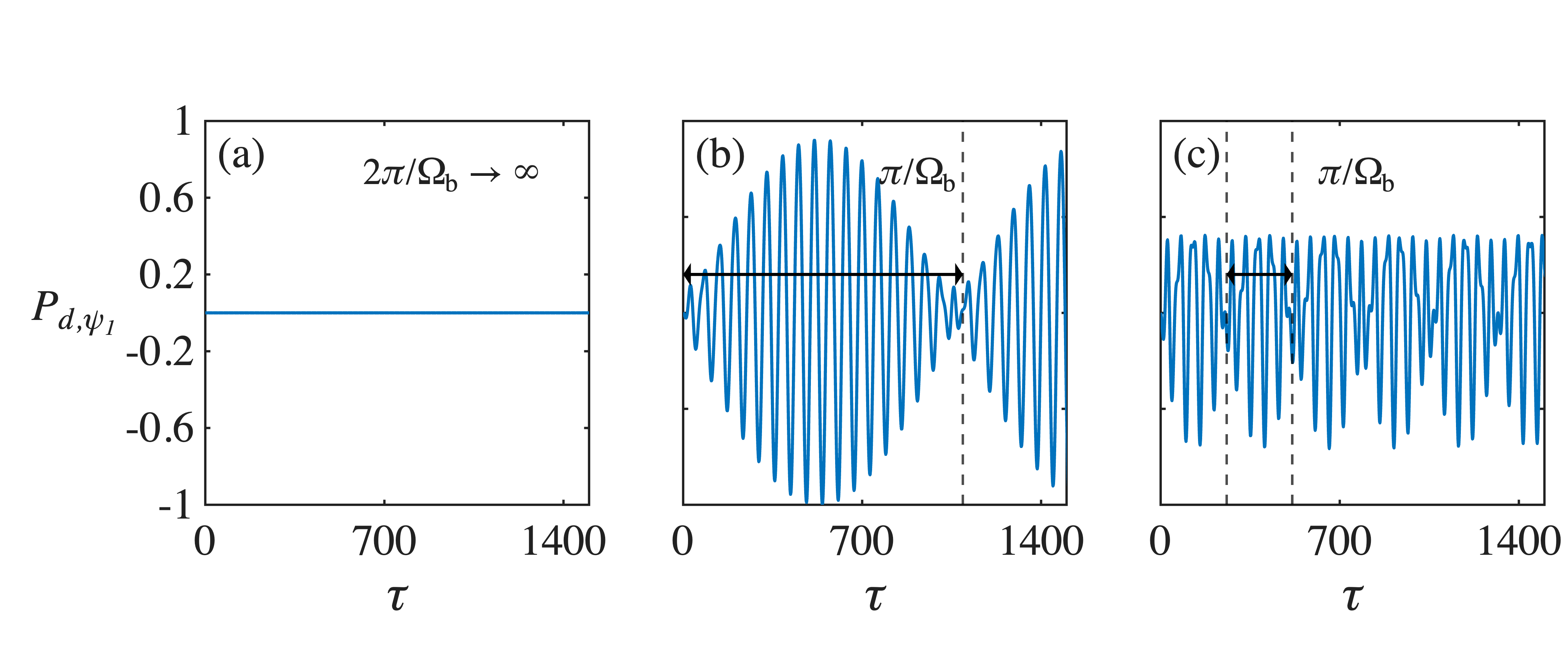}
    \caption{Rabi oscillation pattern of non-local fermion parity $P_{d,\psi_1}$ for different values of the finite-size hybridization: (a) Zero finite-size hybridization with $\epsilon=0$; (b) Small finite-size hybridization with $\epsilon=0.01$; (c) Large finite-size hybridization with $\epsilon=0.05$. The other parameters are chosen as $\epsilon_1=0.01$, $\epsilon_2=0.1$, and on-site energies $E_1 = E_2 = E_d = 0$.}
    \label{fig:05v2SSHbeat}
\end{figure}

For $\epsilon,\epsilon_1,E_d\ll\epsilon_2$, the two Rabi oscillations are nearly resonant and have comparable, amplitudes: $\Omega_1/\Omega_2\approx1$, and $A_1/A_2\approx1$. Meanwhile, both component oscillation amuplitudes are sizable as $A_1\approx1/4$ and $A_2\approx1/4$. Their superposition produces a pronounced beat in the total probability of occupying $\ket{f_1}$ or $\ket{f_4}$ (see Appendix \ref{appendix C}):

\begin{align}
    P' &= |\langle f_1|\psi(\tau)\rangle|^2+|\langle f_4|\psi(\tau)\rangle|^2\nonumber\\
    &\approx \frac{1}{2}-\frac{1}{2}\sin\left[\left(\Omega_1-\Omega_2\right)\tau\right] \sin\left[\left(\Omega_1+\Omega_2\right)\tau\right]
    \label{eq07SSHbeat}
\end{align} 

\noindent To read out this beat, we define an observable on the detector and the first Jackiw-Rebbi zero mode, $\hat{O}=d^\dagger\psi_1+\psi_1^\dagger d+d^\dagger\psi_1^\dagger+\psi_1 d$, where $d^\dagger$ and $\psi_1^\dagger$ are their respective creation operators. The basis states have eigenvalues $\hat{O}\ket{f_1}=-\ket{f_1}$, $\hat{O}\ket{f_4}=-\ket{f_4}$, and $\hat{O}\ket{f_2}=\ket{f_2}$, $\hat{O}\ket{f_3}=\ket{f_3}$ (see Appendix \ref{appendix Observable}). It follows that $\langle\hat{O}\rangle=\bra{\psi(\tau)}\hat{O}\ket{\psi(\tau)}=1-2P'$, so this observable carries the same beat pattern as $P'$.

For the initial state $\ket{\psi(0)}=\ket{oo}$, particle-number conservation further reduces the expectation value to $\langle\hat{O}\rangle=\bra{\psi(\tau)}(d^\dagger\psi_1+\psi_1^\dagger d)\ket{\psi(\tau)}\equiv P_{d,\psi_1}$ (see Appendix \ref{appendix Observable}). Thus, the beat can be read out as the non-local fermion parity between the detector and the first Jackiw-Rebbi zero mode,

\begin{align}
    P_{d,\psi_1} \approx \sin\left[\left(\Omega_1-\Omega_2\right)\tau\right]\sin\left[\left(\Omega_1+\Omega_2\right)\tau\right]
    \label{eq:0702SSHbeat-O}
\end{align}

\noindent This non-local parity is accessible through quantum-capacitance measurements \cite{cxliucapacitance23, MultidimensionalQC}. Such measurements have been proposed for distinguishing parity-even and parity-odd ground states in semiconductor-superconductor systems \cite{CXliu26capacitance, cxliucapacitance23}, and have recently been demonstrated for reading out the joint parity of a pair of MZMs \cite{Kouwenhoven25parityreadout, microsoft25parityreadout}.

\begin{figure}
    \centering
        \includegraphics[width=\linewidth]{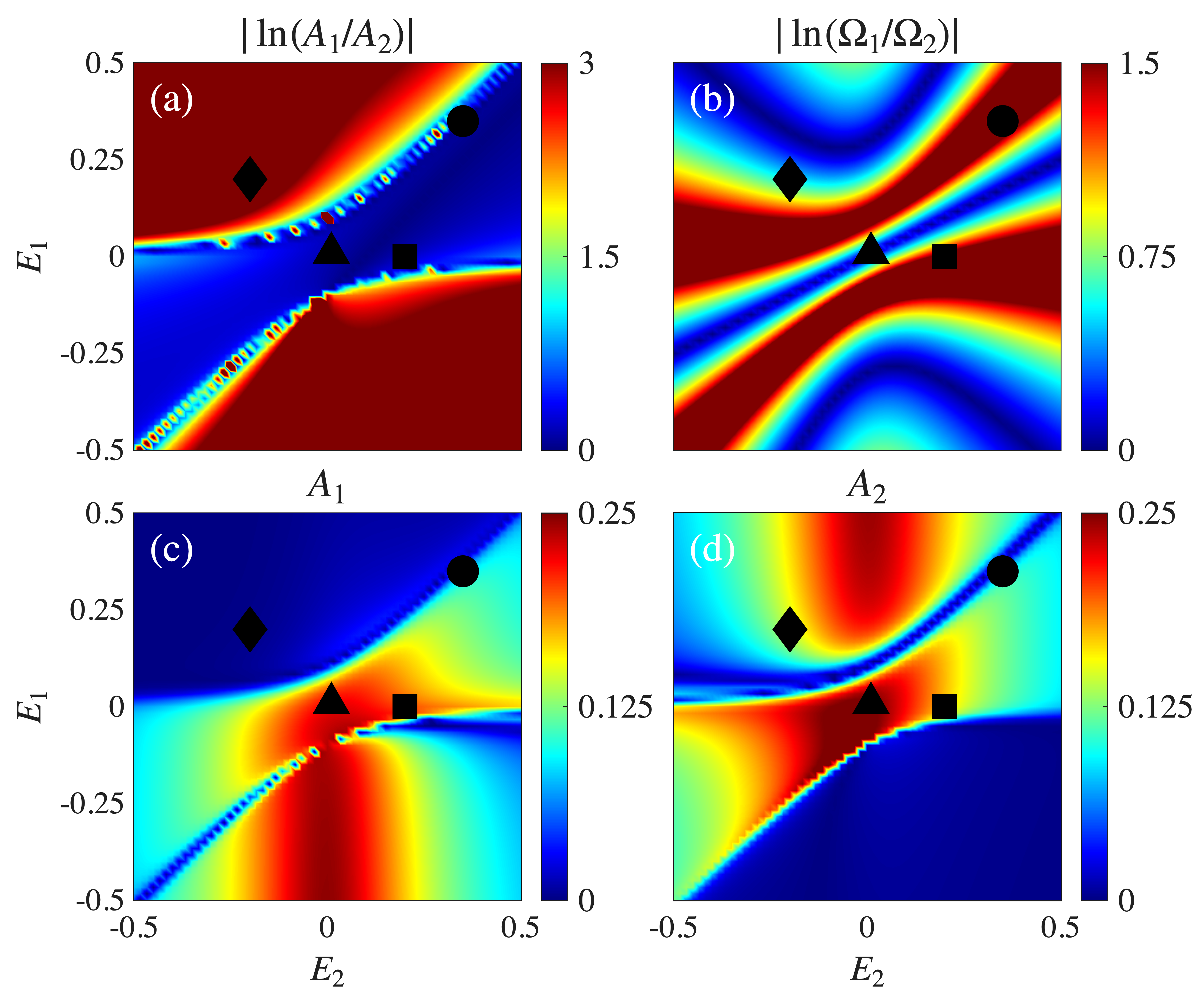}
    \caption{Numerical characterization of the Rabi-beat as a function of the on-site energies $E_1$ and $E_2$. (a) Logarithm of the amplitude ratio $|\ln(A_1/A_2)|$. (b) Logarithm of the frequency ratio $|\ln(\Omega_1/\Omega_2)|$. (c) Amplitude $A_1$. (d) Amplitude $A_2$. The black labels mark four representative points in the $(E_1,E_2)$ parameter space, whose corresponding Rabi-beat patterns are shown in Fig. \ref{fig:0601SSHonsite}. The other parameters are fixed at $\epsilon=\epsilon_1=0.01$, $\epsilon_2=0.1$, and $E_d=0$.}
    \label{fig:06on-siteSSH} 
\end{figure}

\begin{figure}[tb]
    \centering
        \includegraphics[width=\linewidth]{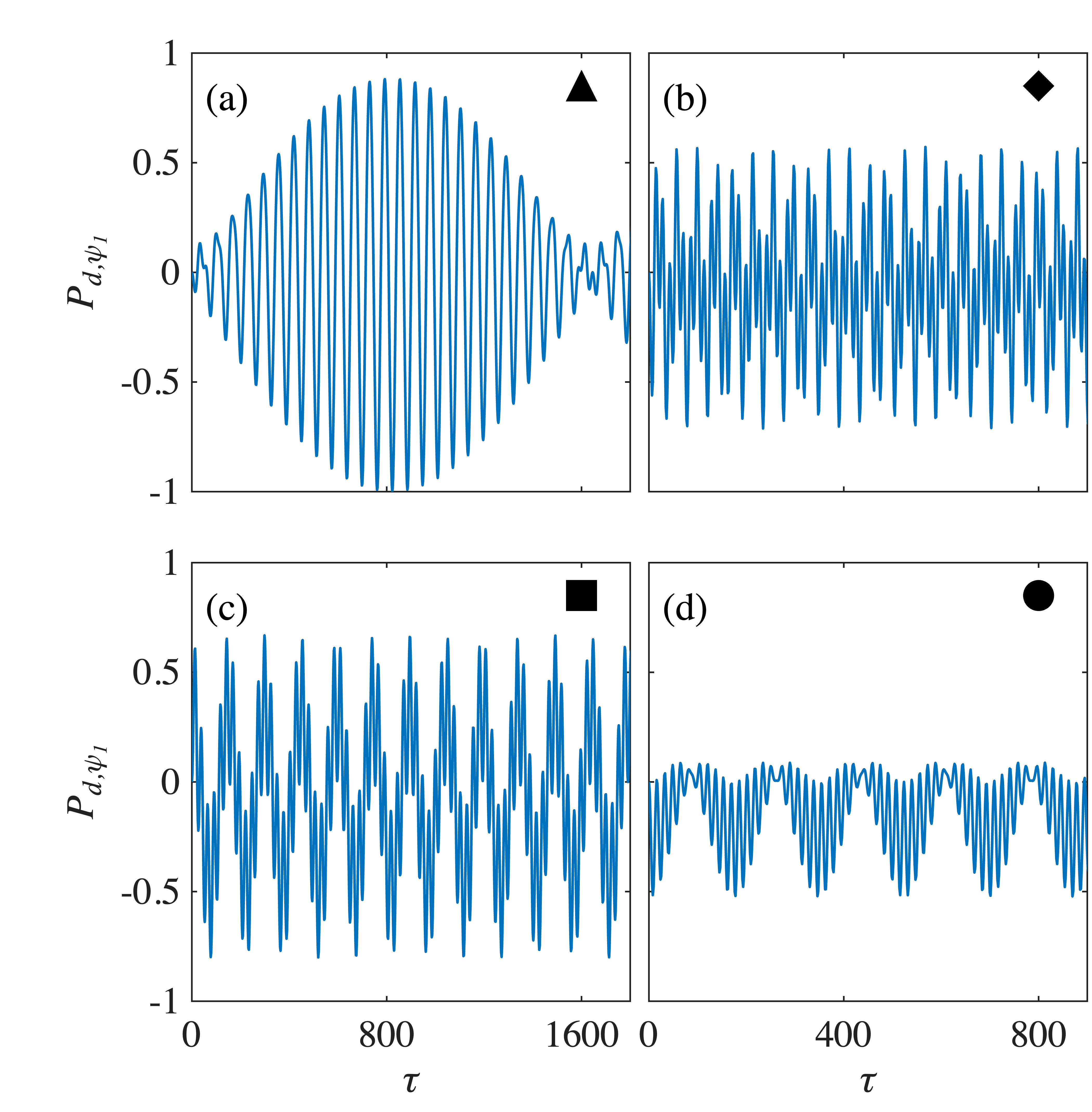}
    \caption{Rabi-beat patterns for four representative sets of on-site energies: (a) $E_1=0.01$, $E_2=0.01$; (b) $E_1=0.2$, $E_2=-0.2$; (c) $E_1=0$, $E_2=0.2$; and (d) $E_1=0.35$, $E_2=0.35$. The black labels in the upper-right corners of the panels indicate the corresponding points in the $(E_1,E_2)$ parameter space marked in Fig. \ref{fig:06on-siteSSH}. The other parameters are fixed at $\epsilon=\epsilon_1=0.01$, $\epsilon_2=0.1$, and $E_d=0$.}
    \label{fig:0601SSHonsite} 
\end{figure}

From Eqs. (\ref{eq06SSHFREQ01})–(\ref{eq:0702SSHbeat-O}), the beat frequency in the regime $\epsilon,\epsilon_1,E_d\ll\epsilon_2$ is $\Omega_b=|\Omega_1-\Omega_2|=|3\epsilon_1\epsilon/\epsilon_2-E_d/2|$. Setting $E_d=0$ gives $\Omega_b=|3\epsilon_1\epsilon/\epsilon_2|$, directly proportional to the finite-size hybridization $\epsilon$.
The three regimes in Fig. \ref{fig:05v2SSHbeat} illustrate this relation. For a sufficiently long chain, $\epsilon=0$ [Fig. \ref{fig:05v2SSHbeat}(a)]: the dynamical-phase constraint $T\ll1/\epsilon$ is automatically satisfied, the beat frequency vanishes, and the beat contribution to $P_{d,\psi_1}$ disappears. For a small but finite $\epsilon$ [Fig. \ref{fig:05v2SSHbeat}(b)], the braiding window $1/\Delta_{\rm bulk}\ll T\ll1/\epsilon$ remains accessible ($\Delta_{\rm bulk}$ indicates the topological gap of the SSH chain). The resulting beat has a long period and an order-unity amplitude, allowing $\epsilon$ to be accessed from $\Omega_b\approx3\epsilon_1\epsilon/\epsilon_2$. For larger $\epsilon$ [Fig. \ref{fig:05v2SSHbeat}(c)], the upper bound on the braiding time may become restrictive, and finite-size hybridization can generate appreciable dynamical phases. The perturbative description breaks down here, while the numerical beat pattern develops a shorter period and a suppressed amplitude.


\subsection{Rabi beat characterizing on-site energies of Jackiw-Rebbi zero modes}\label{subsec:SSHonsite}

Jackiw-Rebbi zero modes are complex Dirac fermion modes, unlike self-conjugate MZMs; consequently, their on-site energies $E_i$ are not constrained to vanish. These on-site energies play a critical role in determining the braiding fidelity of Jackiw-Rebbi zero modes. For a pair of modes $\psi_1$ and $\psi_2$, the low-energy Hamiltonian is $\hat{H}_{\mathrm{SSH}}= E_1\psi_1^\dagger\psi_1+E_2\psi_2^\dagger\psi_2 + ( \epsilon\psi_1^\dagger\psi_2 + \mathrm{h.c.} )$. At $E_1=E_2=0$, it separates into two independent Majorana pairs,
$\hat{H}_{\mathrm{SSH}}= i\frac{\epsilon}{2} \gamma_1 \gamma_2 + i\frac{\epsilon}{2} \tilde{\gamma}_1 \tilde{\gamma}_2$,
where $\psi_1 \equiv (\gamma_1 - i\tilde{\gamma}_1)/2$ and $\psi_2 \equiv (\tilde{\gamma}_2+i\gamma_2)/2$. The unitary symmetry $\hat{\mathcal{R}}$ forbids cross-couplings such as $i\gamma_j\tilde{\gamma}_k$, since $\hat{\mathcal{R}} (i\gamma_j\tilde{\gamma}_k) \hat{\mathcal{R}}^{-1} = -i\gamma_j\tilde{\gamma}_k$ \cite{hong2022unitary}. Thus, braiding $\psi_1$ and $\psi_2$ is equivalent to simultaneously braiding the two independent Majorana pairs, $\gamma_1,\gamma_2$ and $\tilde{\gamma}_1,\tilde{\gamma}_2$, and the Jackiw-Rebbi modes exhibit SPNA statistics \cite{KTLaw_MKP, XJLiu_MKP, hong2022unitary, Symmetry-protected_non-Abelian_MKP, Hong-Yu_Wang_NSR}.
Nonzero on-site energies, $(E_1,E_2)\neq(0,0)$, by contrast, break the symmetry $\hat{\mathcal{R}}$ and allow cross-couplings such as $i\gamma_j\tilde{\gamma}_j$, thereby removing the symmetry protection \cite{hong2022unitary}. They also split the low-energy manifold and generate relative dynamical phases during braiding. Even if these phases are suppressed by choosing an appropriate braiding timescale, the difference between $E_1$ and $E_2$ rotates the ideal equal-weight eigenstates $\ket{\psi_{\pm}}=\frac{1}{\sqrt{2}}(\psi_1^\dagger\ket{0}\pm\psi_2^\dagger\ket{0})$ into combinations with unequal weights of $\psi_1^\dagger\ket{0}$ and $\psi_2^\dagger\ket{0}$ \cite{Wu_NSR}. This deformation can cause infidelity even when the non-Abelian transformation $\psi_1 \rightarrow \psi_2$ and $\psi_2 \rightarrow -\psi_1$ is preserved \cite{ge2025shotnoisesignaturesidentifying}.

The same three conditions identified for the MKC-QD system apply here: the two frequencies should be close, the component amplitudes should be comparable, and each should remain sizable. 
We continue to use the initial state $\ket{\psi(0)}=\frac{1}{\sqrt{2}}(\ket{f_1}+\ket{f_3})=\ket{oo}$ and vary the on-site energies $E_1$ and $E_2$. As in Sec. \ref{SUBSEC:MKC C}, the corresponding amplitudes $A_1,A_2$ and frequencies $2\Omega_1,2\Omega_2$ are obtained numerically because analytic expressions are not readily available for $(E_1,E_2)\neq(0,0)$ (see Appendix \ref{appendix:onsite}).

Figure \ref{fig:06on-siteSSH} maps the frequency ratio $|\ln(\Omega_1/\Omega_2)|$, amplitude ratio $|\ln(A_1/A_2)|$, and individual oscillation amplitudes $A_1$ and $A_2$. All three beat conditions are simultaneously satisfied only near $E_1=E_2=0$. The representative point $E_1=E_2=0.01$ [Fig. \ref{fig:0601SSHonsite}(a) and marked by the black triangle in Fig.~\ref{fig:06on-siteSSH}] lies in this region and produces a clear beat with a substantial amplitude and moderate frequency.
The remaining panels show how different deviations alter the signal. For $E_1=0.2$ and $E_2=-0.2$ [Fig. \ref{fig:0601SSHonsite}(b) and marked by the black diamond in Fig.~\ref{fig:06on-siteSSH}], the component amplitudes are unequal and individually suppressed, producing both a finite minimum envelope width and a weak beat. For $E_1=0$ and $E_2=0.2$ [Fig. \ref{fig:0601SSHonsite}(c) and marked by the black square in Fig.~\ref{fig:06on-siteSSH}], the amplitudes remain comparable and sizable, but the frequency mismatch is large; the resulting beat period is therefore short. Finally, for $E_1=E_2=0.35$ [Fig. \ref{fig:0601SSHonsite}(d) and marked by the black circle in Fig.~\ref{fig:06on-siteSSH}], both the frequency matching and the component amplitudes are strongly degraded. In this last case, the two Jackiw-Rebbi modes still have equal weights in their single-particle eigenstates, but the common energy shift $E_1=E_2\neq0$ changes their detuning relative to the detector and suppresses the Rabi amplitudes.
These results show that the beat frequency and envelope amplitude jointly identify departures from the ideal condition $E_1=E_2=0$ and can guide the tuning of the SSH chain. As in the MKC-QD system, decoherence and noise may obscure the full beat pattern; nevertheless, the beat frequency and envelope amplitude may remain measurable and provide complementary indicators of the conditions for high-fidelity braiding of Jackiw-Rebbi zero modes.


\section{Conclusion and discussion} 
\label{SEC:CONCLUSION}

We have shown that coupling an auxiliary QD detector to an MKC or an SSH chain gives rise to two Rabi oscillation channels within a fixed fermion-parity sector. An appropriate preparation of the initial state enables both channels to be excited simultaneously, converting their frequency mismatch into a beat pattern. The readout is platform dependent: the Rabi beat in the MKC is encoded in the detector occupation $n_{\mathrm{QD}}$, whereas that in the SSH chain is encoded in the non-local fermion parity $P_{d,\psi_1}$ between the detector and a Jackiw-Rebbi zero mode. Fermion-occupation readout and quantum-capacitance measurements have both been demonstrated experimentally, providing experimentally accessible routes to probing these signals \cite{Kouwenhoven25parityreadout, microsoft25parityreadout, CXliu26capacitance, cxliucapacitance23, MultidimensionalQC}.
The Rabi dynamics provides a joint diagnostic of departures from the ideal parameter regimes for non-Abelian braiding. Close to these regimes, the two Rabi oscillations have nearly identical frequencies and comparable, sizable amplitudes, giving rise to a pronounced beat envelope. Different parameter deviations manifest themselves in distinct changes in the beat frequency, the envelope width, or the overall signal amplitude. These complementary signatures thus provide a means of diagnosing imperfections and guiding parameter tuning toward the regimes required for high-fidelity non-Abelian braiding.

Our protocol is related to an earlier proposal in which a QD coupled to overlapping MZMs exhibits Rabi beats \cite{liujie_rabibeat}. There, the initial state is an equal-weight superposition of states with different total fermion parities, $\ket{\psi(\tau=0)}=\ket{o}_{\mathrm{QD}}\otimes(\ket{o}_{\mathrm{MZM}}+\ket{e}_{\mathrm{MZM}})/\sqrt{2}$, requiring coherence between parity sectors. By contrast, the present protocol operates entirely within a fixed total-parity sector and does not require such a parity-mixed preparation.

The proposal is also connected to recent experiments on MKC-based Majorana qubits \cite{Majorana_qubit_MKC_Kouwenhoven}, where coherent Rabi oscillations were demonstrated separately in the total-parity-even and -odd sectors, starting from $\ket{\psi(\tau=0)}=\ket{ee}$ and $\ket{\psi(\tau=0)}=\ket{eo}$, respectively. Since these oscillations have slightly different frequencies and amplitudes, preparing either a coherent superposition or an incoherent mixture of $\ket{ee}$ and $\ket{eo}$ could produce a beat through the same general mechanism. This possibility highlights the experimental relevance of Rabi-beat characterization and is consistent with previous theoretical studies \cite{liujie_rabibeat, LiuCXrabi}.

In summary, the MKC beat probes the ECT-CAR mismatch $|t-\Delta|$ and nonzero on-site energies $E_i$, while the SSH beat probes finite-size hybridization $\epsilon$ and nonzero on-site energies $E_i$. By translating these distinct imperfections into measurable changes in a common dynamical signal, the proposed method offers a practical route to diagnosing and tuning both platforms toward high-fidelity non-Abelian braiding.


\section{Acknowledgments}
We thank Chun-Xiao Liu for fruitful discussions. This work is financially supported by the National Key R\&D Program of China (Grant No. 2024YFA1409000), the Quantum Science and Technology-National Science and Technology Major Project (Grant No. 2021ZD0302400), the National Natural Science Foundation of China (Grant No. 12304194, No. 12574171, and No. 11974271), Shanghai Municipal Science and Technology (Grant No. 24DP2600100), Shanghai Pilot Program for Basic Research - Fudan University 21TQ1400100 (25TQ003), Shanghai Science and Technology Innovation Action Plan (Grant No. 24LZ1400800), and Natural Science Basic Research Program of Shaanxi Province (Grant No. 2026JC-JCQN-004).

\bibliographystyle{apsrev4-2} 
\bibliography{rabi_v2}


\appendix
\onecolumngrid

\section{Formalism of Rabi oscillations and Rabi beats}\label{appendix Rabiosc}

For a two-level Hamiltonian $H=h_z\sigma_z + h_x\sigma_x$ in the basis $\left\{\ket{\psi_1^-},\ket{\psi_1^+}\right\}$, the initial state $\ket{\psi(\tau=0)} = \ket{\psi_1^-}$ gives the transition probability $P_{\psi_1^+}(\tau) = \sin^2\Omega_r\tau\sin^2\theta$, with $\Omega_r=\sqrt{h_z^2+h_x^2}$ and $\sin^2 \theta = \frac{h_x^2}{h_z^2+h_x^2}$. The population oscillates with angular frequency $2\Omega_r$.

A Rabi beat arises when two such oscillations coexist in a four-level system with

\begin{align*}
    \hat{H} &= \hat{H}_1\oplus \hat{H}_2\\
    \hat{H}_i &=h_{z,i}\hat{\sigma}_z + h_{x,i}\hat{\sigma}_x \quad(i=1,2)
\end{align*}

\noindent where $\hat{H}_i$ acts in the subspace spanned by $\left\{\ket{\psi_i^-},\ket{\psi_i^+}\right\}$ ($i=1,2$). For the initial state $\ket{\psi(\tau=0)} = \alpha\ket{\psi_1^-}+\beta\ket{\psi_2^-}$, with $|\alpha|^2+|\beta|^2=1$, the transition probabilities are

\begin{align}
    P_{\psi_1^+}(\tau)&=|\alpha|^2\sin^2\Omega_1\tau\sin^2\theta_1\nonumber\\
    P_{\psi_2^+}(\tau)&=|\beta|^2\sin^2\Omega_2\tau\sin^2\theta_2\label{eqs2}
\end{align}

\noindent where $\Omega_i=\sqrt{h_{z,i}^2+h_{x,i}^2}$ and $\sin\theta_i = h_{x,i}/\Omega_i$. For equal initial-state weights $\alpha=\beta=1/\sqrt{2}$, a pronounced beat requires nearly identical oscillation frequencies ($\Omega_1/\Omega_2\approx1$), comparable amplitudes ($\sin^2\theta_1/\sin^2\theta_2\approx1$), and sizable individual amplitudes ($\sin^2\theta_1,\sin^2\theta_2\sim1$). The summed probability is then

\begin{align}
    P(\tau) &= P_{\psi_1^+}(\tau)+P_{\psi_2^+}(\tau)\nonumber\\
     &=\frac{\sin^2\theta_1+\sin^2\theta_2}{4}\left\{1-\cos\left[\left(\Omega_1-\Omega_2\right)\tau\right]\cos\left[\left(\Omega_1+\Omega_2\right)\tau\right]\right\}+\frac{\sin^2\theta_1-\sin^2\theta_2}{4}\sin\left[\left(\Omega_1-\Omega_2\right)\tau\right]\sin\left[\left(\Omega_1+\Omega_2\right)\tau\right]\nonumber\\
      &\approx -\frac{1}{2}\sin^2\theta_1\cos\left[\left(\Omega_1-\Omega_2\right)\tau\right]\cos\left[\left(\Omega_1+\Omega_2\right)\tau\right]+\frac{1}{2}\sin^2 \theta_1
      \label{eq:appendixrabi01}
\end{align}

\noindent In the equal-amplitude approximation, the rapid oscillation at $\Omega_1+\Omega_2$ is modulated by an envelope governed by $\Omega_b=|\Omega_1-\Omega_2|$. An observable satisfying $\hat{O}\ket{\psi_{1,2}^-}=\lambda_-\ket{\psi_{1,2}^-}$ and $\hat{O}\ket{\psi_{1,2}^+}=\lambda_+\ket{\psi_{1,2}^+}$ exhibits the same beat pattern, since its expectation value is an affine function of $P(\tau)$.

\begin{figure}
    \centering
    \includegraphics[width=0.85\linewidth]{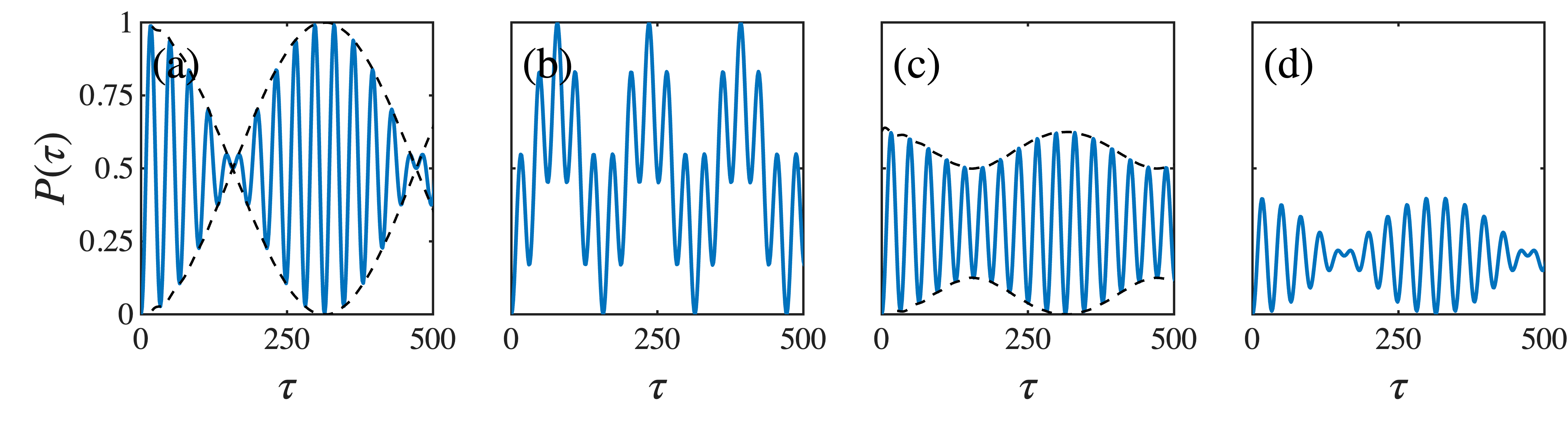}
    \caption{Rabi-beat patterns under different parameter conditions: (a) ideal case, in which all the conditions specified above are satisfied and the approximate expression in Eq.~(\ref{eq:appendixrabi01}) applies; (b) the condition $\Omega_1/\Omega_2\approx1$ is violated; (c) the condition $\sin^2\theta_1/\sin^2\theta_2\approx1$ is violated; and (d) the condition $\sin^2\theta_1,\sin^2\theta_2\sim1$ is violated.}
    \label{fig:appendixrabi01}
\end{figure}

Figure~\ref{fig:appendixrabi01}(a) shows the ideal beat pattern. A large frequency mismatch shortens the beat period and distorts the pattern [Fig.~\ref{fig:appendixrabi01}(b)], an amplitude imbalance produces a finite minimum separation between the envelopes [Fig.~\ref{fig:appendixrabi01}(c)], and small component amplitudes suppress the overall signal [Fig.~\ref{fig:appendixrabi01}(d)], making it difficult to resolve experimentally.

\section{Hamiltonian and energy spectrum of the minimal Kitaev chain–quantum dot system}\label{appendix A}

The Hamiltonian of the MKC-QD system is given by

\begin{align}
            \hat{H}_{\mathrm{MKC-QD}} &= \hat{H}_{\mathrm{MKC}}+\hat{H}_{\mathrm{QD}}+\hat{H}_{\mathrm{T}}\nonumber\\
        \hat{H}_{\mathrm{MKC}} &= E_1d^{\dagger}_1d_1  +E_2d^{\dagger}_2d_2+\left(t d^\dagger_1d_2+\Delta d^\dagger_1d_2^\dagger+\mathrm{h.c.}\right)\nonumber\\
        \hat{H}_{\mathrm{QD}} &= -E_dd^{\dagger}d\nonumber\\
        \hat{H}_{\mathrm{T}}&=\epsilon_1\left(d^\dagger d_1+\mathrm{h.c.}\right)+\epsilon_2 \left(d^\dagger d_2+\mathrm{h.c.}\right)
        \label{model of MKC-QD}
\end{align}

\noindent With the detector decoupled prior to $\tau=0$, its parity states are $\ket{e}_{\mathrm{QD}}=\ket{0}$ and $\ket{o}_{\mathrm{QD}}=d^\dagger\ket{0}$. At the MKC sweet spot ($t=\Delta$ and $E_1=E_2=0$), the corresponding MKC ground and excited states are $\ket{e}_{\mathrm{MKC}}=\frac{1}{\sqrt{2}}\left(1-d_1^\dagger d_2^\dagger\right)\ket{0}$, $\ket{o}_{\mathrm{MKC}}=\frac{1}{\sqrt{2}}\left(d_2^\dagger-d_1^\dagger\right)\ket{0}$, $\ket{\tilde{e}}_{\mathrm{MKC}}=\frac{1}{\sqrt{2}}\left(1+d_1^\dagger d_2^\dagger\right)\ket{0}$, and $\ket{\tilde{o}}_{\mathrm{MKC}}=\frac{1}{\sqrt{2}}\left(d_2^\dagger+d_1^\dagger\right)\ket{0}$. 

Total fermion parity is conserved, so $\hat{H}=\hat{H}_{\mathrm{MKC-QD}}^{\mathrm{even}}\oplus \hat{H}_{\mathrm{MKC-QD}}^{\mathrm{odd}}$. As the two sectors exhibit analogous behavior, we focus on the even-parity basis $\left\{\ket{oo},\ket{ee},\ket{o\tilde{o}},\ket{e\tilde{e}}\right\}$, following the labeling convention in Sec.~\ref{SUBSEC:MKC B}. After switching on $\epsilon_1$ and $\epsilon_2$ at $\tau=0$ and keeping them constant, the Hamiltonian in this basis is

\begin{align}
            \hat{H}_{\mathrm{MKC-QD}}^{\mathrm{even}}&=\begin{pmatrix}
            -E_d-t& -\frac{\epsilon_1+\epsilon_2}{2} &-\frac{E_1-E_2}{2}&\frac{\epsilon_1+\epsilon_2}{2}\\
            -\frac{\epsilon_1+\epsilon_2}{2}&-\Delta&-\frac{\epsilon_1-\epsilon_2}{2}&-\frac{E_1+E_2}{2}\\
            -\frac{E_1-E_2}{2}&-\frac{\epsilon_1-\epsilon_2}{2}&-E_d+t&\frac{\epsilon_1-\epsilon_2}{2}\\
            \frac{\epsilon_1+\epsilon_2}{2}&-\frac{E_1+E_2}{2}&\frac{\epsilon_1-\epsilon_2}{2}&\Delta\\
        \end{pmatrix}
\end{align}

\noindent where the constant term $\frac{1}{2}\left(E_1+E_2\right)\mathbf{I}_{4\times4}$ has been omitted. For $|t-\Delta|\ll t,\Delta$ and $E_1=E_2=0$, we write $\hat{H}_{\mathrm{MKC-QD}}^{\mathrm{even}}=\hat{H}_0+\hat{H}_{\mathrm{I}}$, with

\begin{align}
    \hat{H}_0&=\begin{pmatrix}
                -E_d-t& -\frac{\epsilon_1+\epsilon_2}{2} &0&0\\
            -\frac{\epsilon_1+\epsilon_2}{2}&-\Delta&0&0\\
            0&0&-E_d+t&\frac{\epsilon_1-\epsilon_2}{2}\\
            0&0&\frac{\epsilon_1-\epsilon_2}{2}&\Delta\\     
     \end{pmatrix}\\
     \hat{H}_{\mathrm{I}}&=\begin{pmatrix}
                     0& 0 & 0&\frac{\epsilon_1+\epsilon_2}{2}\\
                     0& 0&-\frac{\epsilon_1-\epsilon_2}{2}&0\\
            0&-\frac{\epsilon_1-\epsilon_2}{2}&0&0\\
            \frac{\epsilon_1+\epsilon_2}{2}&0&0&0\\
     \end{pmatrix}
\end{align}

\noindent Diagonalizing the two blocks of $\hat{H}_0$ gives the eigenstates $\ket{\psi_1^{(0)}}=\left(-\sin\frac{\theta_1}{2},\cos\frac{\theta_1}{2},0,0\right)^{\mathrm{T}}$, $\ket{\psi_2^{(0)}}=\left(\cos\frac{\theta_1}{2},\sin\frac{\theta_1}{2},0,0\right)^{\mathrm{T}}$, $\ket{\psi_3^{(0)}}=\left(0,0,-\sin\frac{\theta_2}{2},\cos\frac{\theta_2}{2}\right)^{\mathrm{T}}$, $\ket{\psi_4^{(0)}}=\left(0,0,\cos\frac{\theta_2}{2},\sin\frac{\theta_2}{2}\right)^{\mathrm{T}}$, with energies $\mathcal{E}_{1}^{(0)}=-\omega_1+\Omega_1$, $\mathcal{E}_{2}^{(0)}=-\omega_1-\Omega_1$, $\mathcal{E}_{3}^{(0)}=-\omega_2+\Omega_2$, and $\mathcal{E}_{4}^{(0)}=-\omega_2-\Omega_2$. Here, $\omega_1=\frac{1}{2}\left(E_d+t+\Delta\right)$, $\omega_2=\frac{1}{2}\left(E_d-t-\Delta\right)$, $\Omega_1=\frac{1}{2}\sqrt{\left(\epsilon_1+\epsilon_2\right)^2+\left(E_d+t-\Delta\right)^2}$, $\Omega_2=\frac{1}{2}\sqrt{\left(\epsilon_1-\epsilon_2\right)^2+\left(E_d-t+\Delta\right)^2}$, $\tan\theta_{1}=\frac{\epsilon_1+\epsilon_2}{E_d+t-\Delta}$, and $\tan\theta_2=\frac{\epsilon_2-\epsilon_1}{E_d-t+\Delta}$.

Only interblock matrix elements of $\hat{H}_{\mathrm{I}}$ are nonzero, so $\mathcal{E}_i^{(1)}=\bra{\psi_i^{(0)}}\hat{H}_{\mathrm{I}} \ket{\psi_i^{(0)}}=0$. The independent nonzero matrix elements are

\begin{align}
\bra{\psi_1^{(0)}}\hat{H}_{\mathrm{I}}\ket{\psi_3^{(0)}}&=-\frac{\epsilon_1}{2}\sin\frac{\theta_1-\theta_2}{2}-\frac{\epsilon_2}{2}\sin\frac{\theta_1+\theta_2}{2}\nonumber\\
\bra{\psi_1^{(0)}}\hat{H}_{\mathrm{I}}\ket{\psi_4^{(0)}}&=-\frac{\epsilon_1}{2}\cos\frac{\theta_1-\theta_2}{2}+\frac{\epsilon_2}{2}\cos\frac{\theta_1+\theta_2}{2}\nonumber\\
\bra{\psi_2^{(0)}}\hat{H}_{\mathrm{I}}\ket{\psi_3^{(0)}}&=\frac{\epsilon_1}{2}\cos\frac{\theta_1-\theta_2}{2}+\frac{\epsilon_2}{2}\cos\frac{\theta_1+\theta_2}{2}\nonumber\\
\bra{\psi_2^{(0)}}\hat{H}_{\mathrm{I}}\ket{\psi_4^{(0)}}&=-\frac{\epsilon_1}{2}\sin\frac{\theta_1-\theta_2}{2}+\frac{\epsilon_2}{2}\sin\frac{\theta_1+\theta_2}{2}\label{eqA01}
\end{align}

\noindent Under the approximation $\epsilon_2\ll\epsilon_1\ll t$ adopted in Sec.~\ref{SUBSEC:MKC B}, the second-order energy corrections $\mathcal{E}_i^{(2)}$ are negligible for the parameters considered, as corroborated by Fig.~\ref{fig:03MKCbeat}. Evolving the initial state $\ket{\psi(0)}=\frac{1}{\sqrt{2}}\left(\ket{oo}+\ket{o\tilde{o}}\right)=\frac{1}{\sqrt{2}}\left(1,0,1,0\right)^{\mathrm{T}}$ under $\hat{H}_0$ gives

\begin{align}
    \ket{\psi(\tau)}=\frac{1}{\sqrt{2}}\begin{pmatrix}
          e^{i\omega_1\tau}\left( \cos\Omega_1\tau+i \sin\Omega_1\tau\cos\theta_1\right)\\
        e^{i\omega_1\tau}\left(i\sin\theta_1\sin\Omega_1 \tau\right)\\
        e^{i\omega_2\tau}\left(\cos\Omega_2\tau+i \sin\Omega_2\tau\cos\theta_2\right)\\
        e^{i\omega_2\tau}\left(i\sin\theta_2\sin\Omega_2 \tau\right)\\
    \end{pmatrix}
\end{align}

\noindent The detector occupation $\hat{N}_{\mathrm{QD}} = d^{\dagger}d$ projects onto $\ket{oo}$ and $\ket{o\tilde{o}}$. Thus $n_{\mathrm{QD}} = |\langle oo|\psi(\tau)\rangle|^2 + |\langle o\tilde{o}|\psi(\tau)\rangle|^2$ yields the beat signal discussed in Sec.~\ref{SUBSEC:MKC B},

\begin{align}
    n_{\mathrm{QD}}\approx\frac{1}{2}\sin^2\theta_1\cos\left[(\Omega_1-\Omega_2)\tau\right]\cos\left[(\Omega_1+\Omega_2)\tau\right] +\frac{1}{2}\cos^2\theta_1+\frac{1}{2}
\end{align}

\noindent which reproduces Eq.~(\ref{eq:03MKCbeat}) upon omitting the constant offset $\frac{1}{2}\cos^2\theta_1+\frac{1}{2}$.


\section{Hamiltonian and spectrum of the SSH-QD system}\label{appendix B}

Using the even-parity basis $\{\ket{oo},\ket{ee},\ket{o\tilde{o}},\ket{e\tilde{e}}\}$ defined in Sec.~\ref{subsec:SSHfinite}, the SSH-QD Hamiltonian reads

\begin{align}
                \hat{H}_{\mathrm{SSH-QD}}^{\mathrm{even}}&=\begin{pmatrix}
            -E_d-\epsilon& -\frac{\epsilon_1+\epsilon_2}{2} &-\frac{E_1-E_2}{2}&\frac{\epsilon_1+\epsilon_2}{2}\\
            -\frac{\epsilon_1+\epsilon_2}{2}&0&-\frac{\epsilon_1-\epsilon_2}{2}&-\frac{E_1+E_2}{2}\\
            -\frac{E_1-E_2}{2}&-\frac{\epsilon_1-\epsilon_2}{2}&-E_d+\epsilon&\frac{\epsilon_1-\epsilon_2}{2}\\
            \frac{\epsilon_1+\epsilon_2}{2}&-\frac{E_1+E_2}{2}&\frac{\epsilon_1-\epsilon_2}{2}&0\\
        \end{pmatrix}
\end{align}

\noindent with the constant term $\frac{1}{2}(E_1+E_2)\mathbf{I}_{4\times4}$ omitted. Throughout Appendices~\ref{appendix B} and \ref{appendix C}, we take $E_1=E_2=0$ and $\epsilon,\epsilon_1,E_d\ll\epsilon_2$. In this limit, $e$ and $\tilde{e}$ label orthogonal states in the degenerate even-parity subspace of the SSH chain. Transforming to the basis in Eq.~(\ref{eqc5}) gives the decomposition $\hat{H}_0'+\hat{H}_{\mathrm{I}}'$, with

\begin{align}
       \hat{H}_0'=\frac{1}{2}\begin{pmatrix}
        -\epsilon_2&\epsilon_2&0&0\\
        \epsilon_2&-\epsilon_2&0&0\\
        0&0&\epsilon_2&-\epsilon_2\\
        0&0&-\epsilon_2&\epsilon_2
    \end{pmatrix}\label{eqc3}
\end{align}

\noindent and

\begin{align}
        \hat{H}_{\mathrm{I}}'&=\frac{1}{2}\begin{pmatrix}
                -(\epsilon+\epsilon_1)&0&-E_d-\epsilon&-\epsilon_1\\
                0&\epsilon+\epsilon_1&\epsilon_1&-E_d+\epsilon\\
                -E_d-\epsilon&\epsilon_1&-(\epsilon-\epsilon_1)&0\\
                -\epsilon_1&-E_d+\epsilon&0&\epsilon-\epsilon_1
            \end{pmatrix}\label{eqc4}
\end{align}

\noindent Here the constant term $-\frac{E_d}{2}\mathbf{I}_{4\times4}$ has also been omitted, and the transformed basis is

\begin{align}
    \ket{f_1}&=\frac{1}{\sqrt{2}}\left(\ket{oo}+\ket{ee}\right),\ket{f_2}=\frac{1}{\sqrt{2}}\left(\ket{o\tilde{o}}+\ket{e\tilde{e}}\right)\nonumber\\
    \ket{f_3}&=\frac{1}{\sqrt{2}}\left(\ket{oo}-\ket{ee}\right),\ket{f_4}=\frac{1}{\sqrt{2}}\left(\ket{o\tilde{o}}-\ket{e\tilde{e}}\right)\label{eqc5}
\end{align}

The unperturbed spectrum and eigenstates of $\hat{H}_0'$ are

\begin{align*}
            \mathcal{E}_1^{(0)}=-\epsilon_2;\quad\ket{\psi_1^{(0)}}&=\frac{1}{\sqrt{2}}\left(1,-1,0,0\right)^{\mathrm{T}}\\
            \mathcal{E}_2^{(0)}=0;\quad\ket{\psi_2^{(0)}}&=\frac{1}{\sqrt{2}}\left(1,1,0,0\right)^{\mathrm{T}}\\
            \mathcal{E}_3^{(0)}=0;\quad\ket{\psi_3^{(0)}}&=\frac{1}{\sqrt{2}}\left(0,0,1,1\right)^{\mathrm{T}}\\
            \mathcal{E}_4^{(0)}=\epsilon_2;\quad\ket{\psi_4^{(0)}}&=\frac{1}{\sqrt{2}}\left(0,0,1,-1\right)^{\mathrm{T}}
\end{align*}

\noindent Degenerate perturbation theory in the zero-energy subspace gives the modified zeroth-order eigenstates and their first-order energy shifts, $\ket{\psi_2'^{(0)}}=\frac{1}{2}(1,1,1,1)^{\mathrm{T}}$, $\mathcal{E}_{2}^{(1)}=-\frac{1}{2}E_d$, and $\ket{\psi_3'^{(0)}}=\frac{1}{2}(1,1,-1,-1)^{\mathrm{T}}$, $\mathcal{E}_{3}^{(1)}=\frac{1}{2}E_d$.
In the basis $\left\{\ket{\psi_1^{(0)}},\ket{\psi_2'^{(0)}},\ket{\psi_3'^{(0)}},\ket{\psi_4^{(0)}}\right\}$, the perturbation is represented by $H''=\begin{pmatrix}
0&-\frac{\epsilon+\epsilon_1}{\sqrt{2}}&0&-\frac{E_d}{2}\\
-\frac{\epsilon+\epsilon_1}{\sqrt{2}}&-\frac{E_d}{2}&0&-\frac{\epsilon-\epsilon_1}{\sqrt{2}}\\
0&0&\frac{E_d}{2}&0\\
-\frac{E_d}{2}&-\frac{\epsilon-\epsilon_1}{\sqrt{2}}&0&0
\end{pmatrix}$. The first-order energy corrections are
        
\begin{align}
    \mathcal{E}_1^{(1)}&=\mathcal{E}_4^{(1)}=0,\nonumber\\
    \mathcal{E}_2^{(1)}&=-\frac{1}{2}E_d\label{eqb02},\\
    \mathcal{E}_3^{(1)}&=\frac{1}{2}E_d,\nonumber
\end{align}

\noindent and the second-order corrections are
\begin{align}
    \mathcal{E}_1^{(2)}&=-\frac{(\epsilon+\epsilon_1)^2}{2\epsilon_2}-\frac{E_d^2}{8\epsilon_2},\nonumber\\
    \mathcal{E}_2^{(2)}&=\frac{2\epsilon\epsilon_1}{\epsilon_2},\nonumber\\
    \mathcal{E}_3^{(2)}&=0,\nonumber\\
    \mathcal{E}_4^{(2)}&=\frac{(\epsilon-\epsilon_1)^2}{2\epsilon_2}+\frac{E_d^2}{8\epsilon_2}.\label{eqb03}
\end{align}

\noindent At $E_d=0$, the first-order splitting of the zero-energy subspace vanishes; for nonzero $\epsilon\epsilon_1$, the second-order perturbation selects the same linear combinations and gives the splitting in Eq.~(\ref{eqb03}).


\section{Evolution of the SSH-QD system}\label{appendix C}
We retain first-order corrections to the eigenstates and second-order corrections to the eigenenergies in $\epsilon/\epsilon_2$, $\epsilon_1/\epsilon_2$, and $E_d/\epsilon_2$. Applying perturbation theory to $H''$ gives the corrected eigenstates
 
\begin{align}
        \ket{\psi_1}&=\mathcal{C}_1\left(1+\frac{\epsilon+\epsilon_1}{2\epsilon_2},-1+\frac{\epsilon+\epsilon_1}{2\epsilon_2},\frac{2(\epsilon+\epsilon_1)+E_d}{4\epsilon_2},\frac{2(\epsilon+\epsilon_1)-E_d}{4\epsilon_2}\right)^{\mathrm{T}}\nonumber\\
        \ket{\psi_2}&=\mathcal{C}_2\left(1-\frac{\epsilon+\epsilon_1}{\epsilon_2},1+\frac{\epsilon+\epsilon_1}{\epsilon_2},1+\frac{\epsilon-\epsilon_1}{\epsilon_2},1-\frac{\epsilon-\epsilon_1}{\epsilon_2}\right)^{\mathrm{T}}\nonumber\\
        \ket{\psi_3}&=\mathcal{C}_3\left(1,1,-1,-1\right)^{\mathrm{T}}\nonumber\\
        \ket{\psi_4}&=\mathcal{C}_4\left(\frac{-2(\epsilon-\epsilon_1)-E_d}{4\epsilon_2},\frac{-2(\epsilon-\epsilon_1)+E_d}{4\epsilon_2},1-\frac{\epsilon-\epsilon_1}{2\epsilon_2},-1-\frac{\epsilon-\epsilon_1}{2\epsilon_2}\right)^{\mathrm{T}} \label{eqc00}
\end{align}

\noindent The normalization coefficients are $\mathcal{C}_1=\frac{1}{\sqrt{\left[2+\frac{8(\epsilon+\epsilon_1)^2+E_d^2}{8\epsilon_2^2}\right]}}\approx\frac{1}{\sqrt{2}}$, $\mathcal{C}_2=\frac{1}{\sqrt{\left(4+\frac{4\epsilon^2+4\epsilon_1^2}{\epsilon_2^2}\right)}}\approx\frac{1}{2}$, $\mathcal{C}_3=\frac{1}{2}$, and $\mathcal{C}_4=\frac{1}{\sqrt{\left[2+\frac{8(\epsilon-\epsilon_1)^2+E_d^2}{8\epsilon_2^2}\right]}}\approx\frac{1}{\sqrt{2}}$. For the initial state $\ket{\psi(\tau=0)}=\frac{1}{\sqrt{2}}(\ket{f_1}+\ket{f_3})=\frac{1}{\sqrt{2}}(1,0,1,0)^{\mathrm{T}}$, the spectral expansion using Eq.~(\ref{eqc00}), $\ket{\psi(\tau)}=\sum_{j=1}^4e^{-i\mathcal{E}_j\tau}\ket{\psi_j}\langle\psi_j|\psi(\tau=0)\rangle$ gives $\ket{\psi(\tau)}=(c_1(\tau),c_2(\tau),c_3(\tau),c_4(\tau))^{\mathrm{T}}$, with

\begin{align}
        c_1(\tau)&\approx\frac{1}{2\sqrt{2}}\left[\left(1+\frac{6(\epsilon+\epsilon_1)+E_d}{4\epsilon_2}\right)e^{-i\mathcal{E}_1\tau}+\left(1-\frac{2\epsilon_1+\epsilon}{\epsilon_2}\right)e^{-i\mathcal{E}_2\tau}+\frac{-2(\epsilon-\epsilon_1)-E_d}{4\epsilon_2}e^{-i\mathcal{E}_4\tau}\right]\nonumber\\
        c_2(\tau)&\approx\frac{1}{2\sqrt{2}}\left[\left(-1-\frac{2(\epsilon+\epsilon_1)+E_d}{4\epsilon_2}\right)e^{-i\mathcal{E}_1\tau}+\left(1+\frac{\epsilon}{\epsilon_2}\right)e^{-i\mathcal{E}_2\tau}+\frac{-2(\epsilon-\epsilon_1)+E_d}{4\epsilon_2}e^{-i\mathcal{E}_4\tau}\right]\nonumber\\
        c_3(\tau)&\approx\frac{1}{2\sqrt{2}}\left[\frac{2(\epsilon+\epsilon_1)+E_d}{4\epsilon_2}e^{-i\mathcal{E}_1\tau}+\left(1+\frac{\epsilon-2\epsilon_1}{\epsilon_2}\right)e^{-i\mathcal{E}_2\tau}+\left(1-\frac{6(\epsilon-\epsilon_1)+E_d}{4\epsilon_2}\right)e^{-i\mathcal{E}_4\tau}\right]\nonumber\\
        c_4(\tau)&\approx\frac{1}{2\sqrt{2}}\left[\frac{2(\epsilon+\epsilon_1)-E_d}{4\epsilon_2}e^{-i\mathcal{E}_1\tau}+\left(1-\frac{\epsilon}{\epsilon_2}\right)e^{-i\mathcal{E}_2\tau}+\left(-1+\frac{2(\epsilon-\epsilon_1)+E_d}{4\epsilon_2}\right)e^{-i\mathcal{E}_4\tau}\right]\label{eqc01}
    \end{align}
 
\noindent where the energies are defined as $\mathcal{E}_j=\mathcal{E}_j^{(0)}+\mathcal{E}_j^{(1)}+\mathcal{E}_j^{(2)}$.

The probabilities $P_{f_i}=|\langle f_i|\psi(\tau)\rangle|^2=|c_i(\tau)|^2$ follow from Eq.~(\ref{eqc01}) (constant offsets omitted):
    \begin{small}
        \begin{align}
        P_{f_1}&=\frac{1}{4}\left\{\left(1-\frac{2\epsilon_1-2\epsilon-E_d}{4\epsilon_2}\right)\cos\left[\left(\mathcal{E}_1-\mathcal{E}_2\right)\tau\right]-\left(\frac{2\epsilon-2\epsilon_1+E_d}{4\epsilon_2}\right)\cos\left[\left(\mathcal{E}_1-\mathcal{E}_4\right)\tau\right]-\left(\frac{2\epsilon-2\epsilon_1+E_d}{4\epsilon_2}\right)\cos\left[\left(\mathcal{E}_2-\mathcal{E}_4\right)\tau\right]\right\}\nonumber\\
        P_{f_2}&=\frac{1}{4}\left\{\left(-1-\frac{2\epsilon_1+6\epsilon+E_d}{4\epsilon_2}\right)\cos\left[\left(\mathcal{E}_1-\mathcal{E}_2\right)\tau\right]+\left(\frac{2\epsilon-2\epsilon_1-E_d}{4\epsilon_2}\right)\cos\left[\left(\mathcal{E}_1-\mathcal{E}_4\right)\tau\right]-\left(\frac{2\epsilon-2\epsilon_1-E_d}{4\epsilon_2}\right)\cos\left[\left(\mathcal{E}_2-\mathcal{E}_4\right)\tau\right]\right\}\nonumber\\
        P_{f_3}&=\frac{1}{4}\left\{\left(1-\frac{2\epsilon_1+2\epsilon+E_d}{4\epsilon_2}\right)\cos\left[\left(\mathcal{E}_2-\mathcal{E}_4\right)\tau\right]+\left(\frac{2\epsilon+2\epsilon_1+E_d}{4\epsilon_2}\right)\cos\left[\left(\mathcal{E}_1-\mathcal{E}_4\right)\tau\right]+\left(\frac{2\epsilon+2\epsilon_1+E_d}{4\epsilon_2}\right)\cos\left[\left(\mathcal{E}_1-\mathcal{E}_2\right)\tau\right]\right\}\nonumber\\
        P_{f_4}&=\frac{1}{4}\left\{\left(-1-\frac{2\epsilon_1-6\epsilon-E_d}{4\epsilon_2}\right)\cos\left[\left(\mathcal{E}_2-\mathcal{E}_4\right)\tau\right]-\left(\frac{2\epsilon+2\epsilon_1-E_d}{4\epsilon_2}\right)\cos\left[\left(\mathcal{E}_1-\mathcal{E}_4\right)\tau\right]+\left(\frac{2\epsilon+2\epsilon_1-E_d}{4\epsilon_2}\right)\cos\left[\left(\mathcal{E}_1-\mathcal{E}_2\right)\tau\right]\right\}\label{eqc04}
    \end{align}
\end{small}

\noindent Equation~(\ref{eqc04}) identifies the dominant oscillations in the subspaces $\{\ket{f_1},\ket{f_2}\}$ and $\{\ket{f_3},\ket{f_4}\}$ at frequencies $2\Omega_1=|\mathcal{E}_1-\mathcal{E}_2|$ and $2\Omega_2=|\mathcal{E}_2-\mathcal{E}_4|$, respectively, with amplitudes $A_1,A_2$ close to $1/4$. Corrections to these amplitudes and the additional oscillatory components, including that at $2(\Omega_1+\Omega_2)=|\mathcal{E}_1-\mathcal{E}_4|$, are of orders $\mathcal{O}(\epsilon/\epsilon_2)$, $\mathcal{O}(\epsilon_1/\epsilon_2)$, and $\mathcal{O}(E_d/\epsilon_2)$. Under the assumed hierarchy, the two subspaces therefore behave as approximately independent Rabi channels. Using the eigenenergies from Appendix~\ref{appendix B}, we obtain

\begin{align}
            \Omega_1&=\frac{1}{2}\left[\epsilon_2+\frac{(\epsilon+\epsilon_1)^2}{2\epsilon_2}+\frac{2\epsilon\epsilon_1}{\epsilon_2}-\frac{E_d}{2}+\frac{E_d^2}{8\epsilon_2}\right]\nonumber\\
    \Omega_2&=\frac{1}{2}\left[\epsilon_2+\frac{(\epsilon-\epsilon_1)^2}{2\epsilon_2}-\frac{2\epsilon\epsilon_1}{\epsilon_2}+\frac{E_d}{2}+\frac{E_d^2}{8\epsilon_2}\right]
\end{align}

\noindent The summed probability defined in Eq.~(\ref{eq07SSHbeat}) is

\begin{align}
   P'&=|\langle f_1|\psi(\tau)\rangle|^2+|\langle f_4|\psi(\tau)\rangle|^2\nonumber\\
    &=\frac{1}{8}\left\{\left(4-\frac{2\epsilon}{\epsilon_2}\right)-\frac{2\epsilon}{\epsilon_2}\cos\left[(\mathcal{E}_1-\mathcal{E}_4)\tau\right]\nonumber
    +\left(2+\frac{2\epsilon}{\epsilon_2}\right)\cos\left[(\mathcal{E}_1-\mathcal{E}_2)\tau\right]+\left(-2+\frac{2\epsilon}{\epsilon_2}\right)\cos\left[(\mathcal{E}_2-\mathcal{E}_4)\tau\right]\right\}\nonumber\\
    &=\frac{1}{2}+\frac{1}{4}\cos(2\Omega_1\tau)-\frac{1}{4}\cos(2\Omega_2\tau)+\left[\mathcal{O}\left(\frac{\epsilon}{\epsilon_2}\right)\right]_{\mathrm{cor}}\label{eqc02_1}\\
    &\approx\frac{1}{2}-\frac{1}{2}\sin\left[\left(\Omega_1+\Omega_2\right)\tau\right]\sin\left[\left(\Omega_1-\Omega_2\right)\tau\right]\label{eqc02}
\end{align}

\noindent The correction in Eq.~(\ref{eqc02_1}) is $\left[\mathcal{O}\left(\epsilon/\epsilon_2\right)\right]_{\mathrm{cor}} = \frac{\epsilon}{4\epsilon_2}\left\{\cos(2\Omega_1\tau)+\cos(2\Omega_2\tau)-\cos\left[2\left(\Omega_1+\Omega_2\right)\tau\right]-1\right\}$. Neglecting this small correction under the assumed hierarchy gives Eq.~(\ref{eqc02}), which reproduces Eq.~(\ref{eq07SSHbeat}) of Sec.~\ref{subsec:SSHfinite}, as confirmed numerically in Fig.~\ref{fig:05v2SSHbeat}.


\section{Parity $P_{d,\psi_1}$ as observable in the SSH-QD system}
\label{appendix Observable}

Because the states $\ket{f_i}$ in Eq.~(\ref{eqc5}) are equal-weight combinations of even- and odd-parity detector states, the detector occupation $\hat{N}_{\mathrm{QD}}$ does not distinguish them, while the total parity $\hat{P}_{\mathrm{tot}}$ is conserved. To resolve the Rabi beat, we introduce the operator

\begin{align}
    \hat{O}=d^\dagger\psi_1+\psi_1^\dagger d+d^\dagger\psi_1^\dagger+\psi_1 d
\end{align}

\noindent which acts on the auxiliary QD detector and the first Jackiw-Rebbi zero mode. Using the fermionic anticommutation relations, one finds

\begin{align}
    \hat{O}\ket{f_1}&=-\ket{f_1}\nonumber\\
    \hat{O}\ket{f_4}&=-\ket{f_4}\label{eq:observable01}\\
    \hat{O}\ket{f_2}&=\ket{f_2}\nonumber\\
    \hat{O}\ket{f_3}&=\ket{f_3}\label{eq:observable02}
\end{align}

\noindent The expectation value of $\hat{O}$ is therefore
\begin{align}
       \bra{\psi(\tau)}\hat{O}\ket{\psi(\tau)}&= -\left(|\langle f_1|\psi(\tau) \rangle|^2+|\langle f_4|\psi(\tau) \rangle|^2\right)+\left(|\langle f_2|\psi(\tau) \rangle|^2+|\langle f_3|\psi(\tau) \rangle|^2\right)\nonumber\\
   &=1-2\left(|\langle f_1|\psi(\tau) \rangle|^2+|\langle f_4|\psi(\tau) \rangle|^2\right)\nonumber\\
   &=1-2P'\label{eq:observable03}
\end{align}

\noindent where $P' = |\langle f_1|\psi(\tau)\rangle|^2+|\langle f_4|\psi(\tau)\rangle|^2$ is defined in Eq.~(\ref{eq07SSHbeat}). Equation~(\ref{eq:observable03}) directly relates the observable to the beat pattern derived in Appendix~\ref{appendix C}.

Consider an initial product state with one electron in the detector and one in the SSH chain (see Appendix~\ref{appendix B}):

\begin{align}
    \ket{\Psi(\tau=0)}&=\alpha\ket{oo}+\beta\ket{o\tilde{o}} = \alpha(\frac{\ket{f_1}+\ket{f_3}}{\sqrt{2}})+\beta(\frac{\ket{f_2}+\ket{f_4}}{\sqrt{2}})\nonumber\\
    &=\left(\frac{\alpha+\beta}{\sqrt{2}}\right)d^\dagger\psi_2^\dagger\ket{0}-\left(\frac{\alpha-\beta}{\sqrt{2}}\right)d^\dagger\psi_1^\dagger\ket{0}
\end{align}

\noindent where $|\alpha|^2+|\beta|^2=1$. The initial state in Sec.~\ref{SEC:SSH} corresponds to $\alpha=1$ and $\beta=0$. Expanding the time evolution in the energy eigenbasis gives

\begin{align}
\bra{\Psi(\tau)}\hat{O}\ket{\Psi(\tau)} = \sum_{j=1}^4\sum_{k=1}^4e^{i\left(\mathcal{E}_j-\mathcal{E}_k\right)\tau}\langle\Psi(\tau=0)|\psi_j\rangle\langle\psi_j| (d^\dagger\psi_1+\psi_1^\dagger d) |\psi_k\rangle\langle\psi_k|\Psi(\tau=0)\rangle \nonumber \\
+ \sum_{j=1}^4\sum_{k=1}^4e^{i\left(\mathcal{E}_j-\mathcal{E}_k\right)\tau}\langle\Psi(\tau=0)|\psi_j\rangle\langle\psi_j| (d^\dagger\psi_1^\dagger+\psi_1d) |\psi_k\rangle\langle\psi_k|\Psi(\tau=0)\rangle
\label{eq:observable04}
\end{align}
 
Particle-number conservation ensures that the vacuum $\ket{0}=\frac{1}{2}(\ket{f_1}+\ket{f_2}-\ket{f_3}-\ket{f_4})$ is an eigenstate for arbitrary parameters, with eigenenergy $\frac{1}{2}(-E_1-E_2+E_d)$ in the shifted spectrum. The remaining even-parity eigenstates may be chosen in the two-particle sector. Since $\langle 0|\Psi(\tau=0)\rangle=0$, the system remains in this sector, and the particle-number-changing term $d^\dagger\psi_1^\dagger+\psi_1d$ in the second line of Eq.~(\ref{eq:observable04}) has zero expectation value. For the initial state $\ket{\psi(\tau=0)}=\frac{1}{\sqrt{2}}(\ket{f_1}+\ket{f_3})=\ket{oo}$ of Sec.~\ref{SEC:SSH}, this gives

\begin{align}
    \bra{\psi(\tau)}\hat{O}\ket{\psi(\tau)} = \bra{\psi(\tau)}(d^\dagger\psi_1+\psi_1^\dagger d) \ket{\psi(\tau)} \end{align}

\noindent Thus $P_{d,\psi_1} = \bra{\psi(\tau)}(d^\dagger\psi_1+\psi_1^\dagger d)\ket{\psi(\tau)}$ directly reveals the Rabi-beat pattern.


\section{Details of the numerical simulations in the MKC-QD and SSH-QD systems}
\label{appendix:onsite}

\subsection{The MKC-QD system}\label{appendix:onsite_sub1}

For the parameter maps in Sec.~\ref{SUBSEC:MKC C}, we use $\ket{\psi(\tau=0)} = \frac{1}{\sqrt{2}}(\ket{oo}+\ket{o\tilde{o}})$ and characterize the detector-occupation signal $n_{\mathrm{QD}}=|\langle oo|\psi(\tau)\rangle|^2+|\langle o\tilde{o}|\psi(\tau)\rangle|^2$ by $|\ln(A_1/A_2)|$, $|\ln(\Omega_1/\Omega_2)|$, and the individual amplitudes $A_1,A_2$. Numerically diagonalizing $\hat{H}_{\mathrm{MKC-QD}}^{\mathrm{even}}(E_1,E_2)$ gives the eigenenergies $\mathcal{E}^{\mathrm{varE}}_j$ and eigenstates $\ket{\phi_j^{\mathrm{varE}}}$ ($j=1,2,3,4$). Following Appendix~\ref{appendix A}, we order the eigenenergies as $\mathcal{E}^{\mathrm{varE}}_3>\mathcal{E}^{\mathrm{varE}}_4>\mathcal{E}^{\mathrm{varE}}_1>\mathcal{E}^{\mathrm{varE}}_2$ and obtain

\begin{align}
    \Omega_1=\frac{1}{2}|\mathcal{E}^{\mathrm{varE}}_1-\mathcal{E}^{\mathrm{varE}}_2|,\nonumber\\
    \Omega_2=\frac{1}{2}|\mathcal{E}^{\mathrm{varE}}_3-\mathcal{E}^{\mathrm{varE}}_4|.\label{eqf01}
\end{align}

\noindent The corresponding amplitudes $A_1,A_2$ at frequencies $2\Omega_1,2\Omega_2$ are extracted as described in Appendix~\ref{appendix:OscillationAmplitude}.

\subsection{The SSH-QD system}\label{appendix:onsite_sub2}

For the parameter maps in Sec.~\ref{subsec:SSHonsite}, we use the same diagnostics for the signal $P_{d,\psi_1} = 1-2\left(|\langle f_1|\psi(\tau)\rangle|^2+|\langle f_4|\psi(\tau)\rangle|^2\right)$, with $\ket{\psi(\tau=0)} = \frac{1}{\sqrt{2}}(\ket{f_1}+\ket{f_3})$. For $(E_1,E_2)\neq(0,0)$, the Hamiltonian in the basis $\{\ket{f_1},\ket{f_2},\ket{f_3},\ket{f_4}\}$ is

\begin{align}
    \hat{H}_{\mathrm{SSH-QD}}^{\mathrm{even}}(E_1,E_2)=\hat{H}_0'+\hat{H}_{\mathrm{I}}'+\hat{H}_{\mathrm{onsite}}(E_1,E_2)
\end{align}

\noindent where $\hat{H}_0'$, $\hat{H}_{\mathrm{I}}'$, and $\ket{f_i}$ are defined in Eqs.~(\ref{eqc3}), (\ref{eqc4}), and (\ref{eqc5}), respectively, and

\begin{align}
    \hat{H}_{\mathrm{onsite}}(E_1,E_2)=\frac{1}{2}\begin{pmatrix}
        0&-E_1&0&E_2\\-E_1&0&E_2&0\\
        0&E_2&0&-E_1\\E_2&0&-E_1&0
    \end{pmatrix}
\end{align}

Diagonalization yields eigenenergies $\mathcal{E}'^{\mathrm{varE}}_j$ and eigenstates $\ket{\phi_j'^{\mathrm{varE}}}$ ($j=1,2,3,4$). Following Appendices~\ref{appendix B} and \ref{appendix C}, we label the vacuum eigenstate as $\ket{\phi_3'^{\mathrm{varE}}}=\frac{1}{2}(1,1,-1,-1)^{\mathrm{T}}$, with $\mathcal{E}'^{\mathrm{varE}}_3=\frac{1}{2}(-E_1-E_2+E_d)$, and order the three remaining eigenenergies as $\mathcal{E}'^{\mathrm{varE}}_1<\mathcal{E}'^{\mathrm{varE}}_2<\mathcal{E}'^{\mathrm{varE}}_4$. As shown in Appendix~\ref{appendix Observable}, the vacuum does not contribute to the dynamics for the chosen initial state. The characteristic frequencies are therefore

\begin{align}
    \Omega_1=\frac{1}{2}|\mathcal{E}'^{\mathrm{varE}}_1-\mathcal{E}'^{\mathrm{varE}}_2|,\\
    \Omega_2=\frac{1}{2}|\mathcal{E}'^{\mathrm{varE}}_2-\mathcal{E}'^{\mathrm{varE}}_4|.
\end{align}

\noindent with the corresponding amplitudes $A_1,A_2$ obtained by the same procedure as for the MKC-QD system.

\subsection{Extraction of the Rabi oscillation amplitudes}
\label{appendix:OscillationAmplitude}

For either system, the time-evolved state is

\begin{align}
    \ket{\psi(\tau)} = \sum_{j=1}^4 k_je^{-i\mathcal{E}^{\mathrm{varE}}_j\tau}\ket{\phi^{\mathrm{varE}}_j}
\end{align}

\noindent with $k_j=\langle\phi^{\mathrm{varE}}_j|\psi(\tau=0)\rangle$. For the SSH-QD system, $\mathcal{E}^{\mathrm{varE}}_j$ and $\ket{\phi_j^{\mathrm{varE}}}$ are replaced by $\mathcal{E}'^{\mathrm{varE}}_j$ and $\ket{\phi_j'^{\mathrm{varE}}}$, respectively. The relevant projectors are $\hat{\Pi} =|oo\rangle\langle oo|+|o\tilde{o}\rangle\langle o \tilde{o}|$ for the MKC-QD system and $\hat{\Pi}=|f_1\rangle\langle f_1|+|f_4\rangle\langle f_4|$ for the SSH-QD system. For a non-degenerate oscillation frequency $2\Omega=|\mathcal{E}^{\mathrm{varE}}_i-\mathcal{E}^{\mathrm{varE}}_j|$, the corresponding amplitude is

\begin{align}
2\big| k_ik_j^*\bra{\phi_i^{\mathrm{varE}}}\hat{\Pi}\ket{\phi_j^{\mathrm{varE}}}\big|\label{eqf02}.
\end{align}

\noindent The overlaps $k_i$ and the matrix elements $\bra{\phi_i^{\mathrm{varE}}}\hat{\Pi}\ket{\phi_j^{\mathrm{varE}}}$ in Eq.~(\ref{eqf02}) are evaluated numerically.

\end{document}